\pdfoutput=1
\documentclass[sigconf,nonacm]{acmart}

\renewcommand\footnotetextcopyrightpermission[1]{}

\usepackage{amsmath,amsfonts}
\usepackage{algorithm}
\usepackage{algorithmic}

\usepackage{graphicx}
\usepackage{xcolor}
\usepackage{booktabs}
\usepackage{multirow}
\usepackage{subcaption}
\usepackage{tikz}
\usetikzlibrary{positioning,backgrounds,arrows.meta}
\usepackage{adjustbox}
\usepackage{enumitem}

\usetikzlibrary{positioning}

\newcommand{\sysname}{ReFine}
\DeclareMathOperator*{\minimize}{minimize}
\usepackage{xspace}
\providecommand{\stitle}[1]{\smallskip \noindent{\bf #1}}
\providecommand{\eg}{e.g.,\xspace}
\providecommand{\Statex}{\item[]}

\begin{document}

\title{\sysname: Reuse Framework for Private Interactive Decision Support Exploration}
\subtitle{(Extended version)}
\subtitlenote{This is the extended version of the paper published in Proc. ACM Manag. Data (PACMMOD), Vol.~5, No.~1 (SIGMOD), February 2027.}

\author{Nada Lahjouji}
\affiliation{%
  \institution{UC Irvine}
  \city{Irvine}
  \country{USA}
}
\author{Shufan Zhang}
\affiliation{%
  \institution{University of Waterloo}
  \city{Waterloo}
  \country{Canada}
}

\author{Xi He}
\affiliation{%
  \institution{University of Waterloo}
  \city{Waterloo}
  \country{Canada}
}

\author{Sharad Mehrotra}
\affiliation{%
  \institution{UC Irvine}
  \city{Irvine}
  \country{USA}
}

\begin{abstract}
Complex decision support queries compare multiple aggregate statistics over sensitive data against thresholds using AND/OR operators.
Accuracy-first differential privacy provides a framework that offers provable accuracy guarantees for these complex queries, such as bounds on false negative or false positive rates, while ensuring data privacy of individuals in the data. However, existing work treats each query independently.
In practice, analysts work interactively, refining a sequence of related queries; answered independently, each refinement pays its full privacy cost, and the budget is exhausted after only a few queries. We present \textsc{ReFine}, a framework that makes accuracy-first decision support interactive: it reuses cached results from prior queries to answer related ones at reduced or zero additional privacy cost, with formal proofs that the false negative and false positive guarantees propagate under each type of refinement. When a request exceeds the remaining budget, \textsc{ReFine} negotiates the closest achievable bounds rather than denying the query. On three real-world datasets, \textsc{ReFine} reduces cumulative privacy cost by 64\% to 83\% and completes up to 3.6$\times$ more queries per session, with sub-millisecond overhead and no guarantee violations on admitted queries.
\end{abstract}

\maketitle

\section{Introduction}
\label{sec:intro}

Complex decision support (DS) queries with multiple aggregate conditions underpin many analytical applications, including clinical diagnosis~\cite{musen2021clinical, sutton2020overview}, building management~\cite{doukas2007intelligent}, KPI evaluation~\cite{dombrowski2013kpi}, and supply chain optimization~\cite{dellino2018reliable, mansouri2012decision}. They commonly arise in online analytical processing (OLAP)~\cite{chaudhuri1997olap}, where analysts compute \emph{group-level aggregates} and compare them to \emph{thresholds} to drive decisions. Such queries are composed of multiple conditions comparing different aggregate statistics to their respective thresholds, combined using AND/OR operators. For instance, identifying prevalent viral diseases that afflict vulnerable populations requires comparing both the count of cases and the average age against their respective thresholds, connected by a conjunction operator. 

These data sources often contain sensitive individual information, and releasing aggregated statistics from them can lead to serious privacy leaks~\cite{dinur2003revealing, dwork2008disclosure}. Differential privacy (DP)~\cite{dwork2006calibrating, dwork2014algorithmic} addresses this by limiting any single record's influence on the output, but does so at the expense of accuracy by adding noise to the data. In DS settings, noisy answers can induce two types of errors: false positives (FP), where false groups (i.e., groups with aggregates that fail the thresholds) are incorrectly accepted, and false negatives (FN), where true groups (i.e., groups with aggregates that pass the thresholds) are missed.
A ``utility-first'' line of work~\cite{ge2019apex, ghayyur2022mide, lahjouji2024probe, ligett2017accuracy, lobo2020dpella, russo2025quotients, raisa2026accuracyfirst}
has therefore argued for specifying target utility and maximizing privacy subject to that requirement, rather than fixing a privacy budget and optimizing utility. This approach provides a formal guarantee on the query answer and therefore confidence in the decision made based on it, while also offering the opportunity for tighter privacy provided that the utility requirements are met.

Prior work has made significant progress on accuracy-first differential privacy for decision support queries.
APEx~\cite{ge2019apex} introduced the paradigm but does not differentiate between FP and FN errors, and leaves errors unbounded in an uncertainty region close to the threshold. MIDE~\cite{ghayyur2022mide} overcomes this limitation by offering formal FN rate (FNR) bounds irrespective of where data points lie, but only provides bounds on FNs; the FP rate (FPR) depends entirely on the data distribution and cannot be pre-determined before running the mechanism.
ProBE~\cite{lahjouji2024probe} addresses this issue and achieves dual $(\beta, \alpha)$ guarantees for FNR and FPR, and supports complex queries composed of multiple conditions connected by AND/OR operators, with minimal privacy loss through a Lagrangian budget apportionment technique.
Threshold classification lets these mechanisms concentrate certification near the decision boundary, so confidently classified groups cost no extra budget. \sysname{} targets these threshold queries, and plain aggregates without a threshold would need numeric-accuracy guarantees.
However, all three systems model query answering as a one-shot problem: each query is treated independently with no memory of prior results. In practice, analysts rarely issue queries in isolation. The nature of decision support is inherently interactive: an analyst issues an initial query, inspects the results, and then refines their analysis by tightening accuracy bounds, adjusting thresholds, changing logical operators, pivoting across predicates, or combining previously queried metrics. Under the one-shot paradigm, each such refinement incurs the full privacy cost as if it were an entirely new query, causing the cumulative privacy budget to grow linearly with the number of interactions even when successive queries are closely related.

\begin{table}[t]
\caption{Example interactive session exercising the five types of query refinement. The seed query is \texttt{SELECT dept FROM Employees GROUP BY dept HAVING COUNT(*) \textgreater{} 100 AND AVG(sal) \textgreater{} 50K.} %
}
\label{tab:example-session}
\centering
\small
\begin{adjustbox}{max width=\linewidth}
\begin{tabular}{@{}lccl@{}}
\toprule
\textbf{Queries} & $\boldsymbol{\beta}$-FNR & $\boldsymbol{\alpha}$-FPR & \textbf{Refinement} \\
\midrule
Q (seed): CNT($*$) $>$ 100 $\wedge$ AVG(sal) $>$ 50K & 0.10 & 0.20 & seed \\
Q1: $\equiv$ Q with tighter bounds              & 0.05 & 0.10 & bound tightening \\
Q2: CNT($*$) $>$ 120 $\wedge$ AVG(sal) $>$ 55K  & 0.05 & 0.10 & threshold change \\
Q3: CNT($*$) $>$ 120 $\vee$ AVG(sal) $>$ 55K    & 0.05 & 0.10 & AND to OR \\
Q4: AVG(sal) $+$ AVG(bonus) $>$ 70K             & 0.05 & 0.10 & function transform \\
Q5: Q over sub-population (region $=$ NE)       & 0.05 & 0.10 & predicate decomp. \\
\bottomrule
\end{tabular}
\end{adjustbox}
\end{table}

Such interactive refinements directly correspond to the session patterns long documented in the OLAP and exploratory-analysis literature~\cite{rizzi2014cubeload, chaudhuri1997olap}: bound tightening, threshold shifts, structural pivots between AND/OR formulations, function transforms over previously queried metrics, and predicate refinements over sub-populations. Table~\ref{tab:example-session} illustrates a representative session that exercises each of these five refinement types. The seed query's noisy aggregates support reuse for Q1 (tighter bounds), Q2 (shifted thresholds), and Q3 (AND to OR). Q4 reuses the cached \texttt{AVG(sal)} and adds fresh noise only for \texttt{AVG(bonus)}, and Q5 can be decomposed once the row sets it needs are cached. Under independent execution, every query pays its full privacy cost.
This observation motivates the central question of this work: how can we systematically reuse cached results from previous differentially private queries to answer new, related queries while maintaining formal FNR and FPR guarantees? Answering this question introduces several challenges.

First, different types of query refinements admit fundamentally different reuse strategies. %
Each query refinement listed in Table~\ref{tab:example-session} requires a distinct formal treatment with different privacy cost implications. A systematic framework to identify when reuse is possible and how to exploit it for each type of refinement is thus needed. This problem is not addressed by existing DP caching work~\cite{KostopoulouTCGL23turbo, mazmudar2022cache, ZhangH23dprovdb}, which targets numerical error bounds on value-returning queries rather than FNR/FPR guarantees on set-returning threshold-classification queries.

Second, the cache must store not only final query answers but also intermediate results at the right granularity to maximize reuse opportunities. Specifically, the system must maintain the full DP state of each release: the noisy aggregate vector, the uncertainty region, the achieved bounds, and the privacy cost. The design of this multi-layer cache structure, including what to store and how to efficiently identify maximal overlap with incoming queries, requires new data structures and algorithms tailored to the set-valued outputs and FNR/FPR guarantees of DS queries.

Third, when a requested query cannot be answered within the remaining privacy budget, the system should be able to propose alternative queries (e.g., with relaxed bounds or adjusted parameters) that can be answered at lower cost, presenting the analyst with meaningful trade-offs rather than simply denying the query. This requires translating opaque privacy constraints into analyst-facing quality trade-offs expressed in terms of $(\beta, \alpha)$ bounds, a negotiation problem largely unexplored in the DP literature.

In this paper, we propose \sysname{} (\textbf{Re}use \textbf{F}ramework for Private \textbf{In}teractive Decision Support \textbf{E}xploration), a framework for differentially private interactive decision support that addresses the three challenges above. At its core, \sysname{} proposes a reuse framework that supports multiple types of query changes, including threshold changes, bound tightening, logical structure modifications, linear combinations of cached aggregate functions, and predicate decomposition, with minimal additional privacy loss while maintaining formal FNR and FPR guarantees. To enable efficient reuse, \sysname{} uses a cache graph structure that stores not only atomic sub-query results but also composed sub-expressions, enabling efficient lookup of maximal reusable subgraphs when a new query arrives and fast insertion of new results upon execution. Finally, \sysname{} supports a negotiation mechanism wherein queries requesting accuracy bounds that cannot be met within the remaining privacy budget result in a counteroffer with relaxed bounds or adjusted parameters that can be satisfied at lower cost, allowing the analyst to accept an alternative rather than receiving an outright denial. Our main contributions are as follows:

\begin{itemize}[left=0pt]
    \item We define a set of reuse mechanisms that answer a refined query from cached results, and prove that the false negative and false positive guarantees propagate under each of the five refinement types. This cross-query reasoning is absent from prior accuracy-first DP, which answers each query independently.

    \item We design a three-layer cache with boundary-indexed lookup for efficient reuse identification.

    \item We propose a negotiation framework with bound-based and coverage-based alternatives under an admin-configurable relaxation cap, enabling meaningful analyst interaction when budget is constrained.

    \item We evaluate \sysname{} on three real-world datasets across four session patterns, demonstrating 64\% to 83\% cumulative privacy savings and up to 3.6$\times$ more queries completed under fixed privacy budgets compared to independent query execution, with sub-millisecond cache lookup latency and zero empirical false negative or false positive violations.
\end{itemize}

\section{Problem Statement}
\label{sec:background}

This section recalls the differential privacy concepts and the class of decision-support (DS) queries. We first review the relevant DP definitions, then formalize DS queries and the notion of a query \emph{session}, and finally state the limitations of existing mechanisms and the interactive problem \sysname{} addresses.

\subsection{Differential Privacy}
\label{sec:bg-dp}
We recall some key definitions of privacy used in this work.

\begin{definition}[Differential Privacy (DP)~\cite{dwork2006calibrating, dwork2014algorithmic}]
\label{def:dp}
We say a randomized mechanism $\mathcal{M} : \mathcal{D} \to \mathcal{O}$ is $\epsilon$-DP if 
$\Pr[\mathcal{M}(D) = O] \le e^\epsilon \Pr[\mathcal{M}(D') = O]$
for any set of outputs $O \subseteq \mathcal{O}$, and any pair of neighboring databases $D, D'$ such that $|D \setminus D' \cup D' \setminus D| = 1$. 
\end{definition}

\begin{theorem}[Laplace Mechanism~\cite{dwork2006calibrating}]
\label{thm:laplace}
Given a function $f: \mathcal{D} \to \mathbb{R}^d$, the Laplace Mechanism that outputs $f(D) + (\eta_1, \ldots, \eta_d)$, where each $\eta_j$ is drawn independently from $\mathrm{Lap}(\Delta f / \epsilon)$, satisfies $\epsilon$-DP.
\end{theorem}

\noindent Here, $\Delta f$ is the $\ell_1$ \emph{sensitivity} of $f$, defined as $\Delta f = \max_{D \sim D'} \|f(D) - f(D')\|_1$ over all neighboring database pairs. 

When multiple DP mechanisms are applied to the same dataset, their privacy guarantees compose as follows.

\begin{theorem}[Sequential Composition~\cite{dwork2014algorithmic}]
\label{thm:seq-comp}
Let $\mathcal{M}_1, \ldots, \mathcal{M}_k$ be $k$ algorithms that satisfy $\epsilon_1, \ldots, \epsilon_k$-differential privacy respectively. The sequence of $\mathcal{M}_1, \ldots, \mathcal{M}_k$ provides $\sum_{i=1}^{k} \epsilon_i$-differential privacy.
\end{theorem}

\begin{definition}[Session Privacy Budget]
\label{def:session-budget}
The data controller sets a session privacy budget $\epsilon_{\mathrm{tot}}$. Before query $Q_t$, the remaining budget is $\epsilon_{\mathrm{rem}}=\epsilon_{\mathrm{tot}}-\sum_{i<t}\Delta\epsilon_i$, where $\Delta\epsilon_i$ is the committed incremental cost of $Q_i$, including executions whose answers were not admitted. Each execution must satisfy $\Delta\epsilon_t\leq\min(\epsilon_{\max},\epsilon_{\mathrm{rem}})$ for the per-query cap $\epsilon_{\max}$.
\end{definition}

\subsection{DS Queries and Accuracy Requirements}
\label{sec:bg-queries}

A DS query consists of a set of aggregate threshold queries connected through logical operators ($\cap$ and $\cup$). Specifically, an aggregate threshold query returns the groups (values of a GROUP BY key) whose aggregate values exceed the set thresholds. We present the formal definitions as follows.

\begin{definition}[Atomic Aggregate Threshold Query~\cite{ge2019apex, lahjouji2024probe}]
\label{def:atomic}
An atomic aggregate threshold query $Q^{\Lambda, f}_{g(\cdot) > C}$ consists of: (i)~an aggregate function $g(\cdot)$ whose sensitivity can be computed (e.g.\ AVG or COUNT); (ii)~a set of groups $\Lambda = \{\lambda_1, \lambda_2, \ldots, \lambda_k\}$ representing the objects that the query iterates over; (iii)~a set of corresponding thresholds $C = \{c_1, c_2, \ldots, c_k\}$ for each group; and (iv)~an optional filter $f$. This query returns all groups whose aggregate over their satisfying tuples exceeds the threshold:
\[
Q^{\Lambda, f}_{g(\cdot) > C}(D) = \{\lambda_i \in \Lambda \mid g(D^f_{\lambda_i}) > c_i\}
\]
\end{definition}

In SQL form, an atom is \texttt{SELECT key, g FROM D WHERE f GROUP BY key HAVING g \textgreater{} c}: the groups $\Lambda$ are the values of the GROUP BY key, the filter $f$ is the WHERE clause, and the threshold test is the HAVING clause. In the seed query of Table~\ref{tab:example-session}, the first atom groups \texttt{Employees} by \texttt{dept} ($\Lambda$), applies no filter, and returns the departments with \texttt{COUNT(*)} $> 100$.
In Q5, $\lambda_i$ is a department, and the WHERE predicate $f$ is $\texttt{region = NE}$ that selects the rows of $D^f_{\lambda_i}$ within it. Groups partition the rows, while WHERE predicates select them.

For brevity, we refer to an atomic aggregate threshold query as an \emph{atom} throughout the rest of the paper, and omit the aggregate functions $\mathcal{G}$ and thresholds $\mathcal{C}$ in the following expression. A complex DS query $Q^{\Lambda, \mathcal{F}}$ is composed of $n$ atoms $Q_{a_1}, \ldots, Q_{a_n}$ sharing the same group set $\Lambda$ but with different filters $\mathcal{F} = \{f_1, \ldots, f_n\}$, aggregate functions $\mathcal{G} = \{g_1, \ldots, g_n\}$, and thresholds $C = \{c_1, \ldots, c_n\}$, connected by AND/OR operators ($\cap$, $\cup$). Using a context-free grammar~\cite{lahjouji2024probe}, a complex DS query can be defined recursively as:
\begin{align}
Q^{\Lambda, \mathcal{F}} &\to Q_a \\
Q^{\Lambda, \mathcal{F}} &\to Q^{\Lambda, \mathcal{F}_{i_1}} \cap Q^{\Lambda, \mathcal{F}_{i_2}} \\
Q^{\Lambda, \mathcal{F}} &\to Q^{\Lambda, \mathcal{F}_{i_1}} \cup Q^{\Lambda, \mathcal{F}_{i_2}}
\end{align}

\noindent\textbf{Utility measures.}
Decision support applications require setting a bound on the FN and FP errors while minimizing privacy loss.

\begin{definition}[Bound on FNR/FPR~\cite{lahjouji2024probe}]
\label{def:fnr-fpr}
Let $\mathcal{M} : \mathcal{D} \to O$ be a randomized mechanism that answers a complex DS query $Q^{\Lambda, \mathcal{F}}$. We say $\mathcal{M}$ satisfies (i)~a $\beta$-bound on the FNR if for any database $D \in \mathcal{D}$, for all groups $\lambda_i \in \Lambda$:
\begin{equation}
\Pr[\lambda_i \notin \mathcal{M}(D) \mid \lambda_i \in Q^{\Lambda, \mathcal{F}}(D)] \leq \beta
\end{equation}
and (ii)~a $\alpha$-bound on the FPR if for all groups $\lambda_i \in \Lambda$:
\begin{equation}
\Pr[\lambda_i \in \mathcal{M}(D) \mid \lambda_i \notin Q^{\Lambda, \mathcal{F}}(D)] \leq \alpha
\end{equation}
\end{definition}

The $\beta$ and $\alpha$ accuracy bounds are user-set parameters that depend on the nature of the decision support application. For instance, a medical diagnosis application may choose to emphasize the FNR over the FPR if the absence of disease detection is more critical than an erroneous detection. Throughout the rest of the paper we use $\mathrm{FNR}(\mathcal{M}, Q, D)$ and $\mathrm{FPR}(\mathcal{M}, Q, D)$ to denote the realized false-negative and false-positive rates of mechanism $\mathcal{M}$ when answering query $Q$ on database $D$, as bounded by the probabilities above.

APEx, MIDE, and ProBE~\cite{ge2019apex,ghayyur2022mide,lahjouji2024probe} concentrate certification near the threshold. 
These DP systems allow groups far from the threshold to be classified with confidence at no further privacy cost, so we can enforce $(\beta,\alpha)$ more cheaply than uniform numeric accuracy for every group would allow. \sysname{}'s reuse rules build on this threshold structure, and plain aggregate queries would need a separate numeric-accuracy guarantee.

\begin{definition}[Query Session]
\label{def:session}
A \emph{session} $\mathcal{S} = (Q_1, Q_2, \ldots)$ is a sequence of DS queries issued one at a time by an analyst, where each query $Q_t \in \mathcal{S}$ carries a utility request $(\beta_t, \alpha_t)$ bounding its FNR and FPR. Successive queries in $\mathcal{S}$ are typically related, each refining an earlier one (Table~\ref{tab:example-session}).
\end{definition}

\subsection{Limitations of One-Shot Mechanisms}
\label{sec:problem}
\label{sec:problem-limitations}

Existing accuracy-first mechanisms answer each query in isolation. ProBE~\cite{lahjouji2024probe} certifies the $(\beta, \alpha)$ bounds of a single query but keeps no memory of prior results, and RelaxPrivacy~\cite{PrivacyRelax} refines a previously answered query to tighter accuracy but supports no change to its structure, predicates, thresholds, or operators (both detailed in \S\ref{sec:bg-primitives}). A session of related queries therefore pays the full privacy cost of every refinement.

Existing DP caching systems~\cite{KostopoulouTCGL23turbo,mazmudar2022cache,ZhangH23dprovdb} track numerical error on noisy values, whereas DS queries return groups under FNR and FPR requirements. A cache for DS queries therefore needs full releases (\S\ref{sec:cache-structure}), threshold-aware reuse checks, and rules that compose FNR and FPR through AND/OR. \sysname{} contributes this cross-query reuse layer for related queries in $\mathcal{S}$.

\subsection{The Interactive Decision Support Problem}
\label{sec:problem-formulation}

Given a session $\mathcal{S}$,
two budgets apply: a session-level budget $\epsilon_{\text{tot}}$ (set by the data controller) and a per-query cap $\epsilon_{\max}$ (a system parameter).
Each execution follows Definition~\ref{def:session-budget}, which charges its incremental cost $\Delta\epsilon_t$ against both budgets. The system maintains a cache $\mathcal{C}$ of prior releases. At each round $t$, it must (i)~check whether $Q_t$ is answerable from $\mathcal{C}$ at $\Delta\epsilon = 0$; (ii)~otherwise find the minimum $\Delta\epsilon$ given $\mathcal{C}$; (iii)~if $\Delta\epsilon > \epsilon_{\text{rem}}$, propose a minimal relaxation $(\beta', \alpha')$.

\stitle{Reuse problem}.
Write $\mathrm{FNR}(Q_t, \mathcal{C}, \Delta\epsilon)$ and $\mathrm{FPR}(Q_t, \mathcal{C}, \Delta\epsilon)$ for the false-negative and false-positive rates (Definition~\ref{def:fnr-fpr}) of \sysname{}'s answer to $Q_t$ that reuses cache $\mathcal{C}$ and spends incremental cost $\Delta\epsilon$. The optimization problem at each round is
\begin{equation}
\label{eq:interactive-opt}
\begin{aligned}
\minimize \quad & \Delta\epsilon \\
\text{subject to} \quad & \mathrm{FNR}(Q_t, \mathcal{C}, \Delta\epsilon) \leq \beta_t \\
& \mathrm{FPR}(Q_t, \mathcal{C}, \Delta\epsilon) \leq \alpha_t \\
& \Delta\epsilon \leq \epsilon_{\text{rem}}.
\end{aligned}
\end{equation}

\stitle{Negotiation problem}.
When Eq.~\eqref{eq:interactive-opt} is infeasible, the system returns the closest feasible bounds $(\beta', \alpha')$ to the request:
\begin{equation}
\label{eq:negotiation-opt}
\begin{aligned}
\minimize_{(\beta', \alpha'),\, \Delta\epsilon} \quad & d\bigl((\beta', \alpha'),\, (\beta_t, \alpha_t)\bigr) \\
\text{subject to} \quad & \mathrm{FNR}(Q_t, \mathcal{C}, \Delta\epsilon) \leq \beta' \\
& \mathrm{FPR}(Q_t, \mathcal{C}, \Delta\epsilon) \leq \alpha' \\
& \Delta\epsilon \leq \epsilon_{\text{rem}} \\
& (\beta', \alpha') \succeq (\beta_t, \alpha_t)
\end{aligned}
\end{equation}
where $d(\cdot, \cdot)$ is a proximity metric (\S\ref{sec:negotiation}) and $(\beta', \alpha') \succeq (\beta_t, \alpha_t)$ requires no tightening relative to the request. The output is a ranked set of alternatives.

\section{\sysname{} Overview}
\label{sec:overview}
\label{sec:reuse}

This section gives a high-level view of \sysname{}: the cache abstraction
that the reuse algorithms operate over (\S\ref{sec:overview-cache-ops})
and the end-to-end query processing flow that orchestrates them
(\S\ref{sec:overview-system}); the categories of query refinement are
previewed here and treated in detail in \S\ref{sec:algos}.

\subsection{Cache Operations}
\label{sec:overview-cache-ops}

\sysname{} maintains a cache $\mathcal{C}$ of prior DP releases. A
\emph{cached release} corresponds to one previously executed atom including noisy aggregates and related parameter values. 
An atom is \emph{fresh} when no cached release can answer
it, in which case the underlying accuracy-first mechanism (\S\ref{sec:bg-primitives}) executes it from scratch at full privacy cost.
The reuse algorithms interact with the cache through three operations, including (1) \textsc{Lookup}: search for relevant atoms from the cache for the new query; (2) \textsc{Insert}: store a fresh release in the cache; and (3) \textsc{Evict}: discard entries in the cache under memory pressure. We detail each function in its respective section of
\S\ref{sec:cache}.

\begin{table}[t]
\caption{Reuse categories (\S\ref{sec:algos}) and their additional privacy cost (\S\ref{sec:reuse-pipeline}) at $t{+}1$: $\Delta\epsilon_\beta$ certifies $\beta$ via the refinement primitive, and $\Delta\epsilon_\alpha$ certifies $\alpha$ via the FPR-certification step (zero if the cached release already meets $\alpha$).} 
\label{tab:reuse-categories}
\centering
\small
\begin{adjustbox}{max width=\linewidth}
\begin{tabular}{@{}llc@{}}
\toprule
\textbf{Categories} & \textbf{What changes} & \textbf{Additional Cost} \\
\midrule
\textbf{C1}. Bound tightening & $\beta$ and/or $\alpha$ & $\Delta\epsilon_\beta + \Delta\epsilon_\alpha$ \\
\textbf{C2}. Threshold change & Threshold $c$ & $\Delta\epsilon_\alpha$ \\
\textbf{C3}. Function transformation & Aggregate function & $\Delta\epsilon_\alpha$ \\
\textbf{C4}. Predicate decomposition\ & WHERE clause & $\Delta\epsilon_\alpha$ \\
\textbf{C5}. Logical reuse & AND/OR switch & $\Delta\epsilon_\alpha$ (0 if cached $\alpha$ fits)$^{\dagger}$ \\
\bottomrule
\end{tabular}
\end{adjustbox}
\par\smallskip{\footnotesize $^{\dagger}$May additionally incur $\Delta\epsilon_\beta$ when component bounds must be tightened (\S\ref{sec:reuse-multi-atom}).}
\end{table}

Three principles guide \sysname{}'s use of the cache: (i)~\emph{post-processing reuse}, computations over prior DP outputs incur no additional privacy cost; (ii)~\emph{utility guarantees preserved}, every reuse operation produces a release whose $(\beta, \alpha)$ bounds are derivable from the cached releases it builds on and is returned only if those bounds meet the request; and (iii)~\emph{budget-aware execution}, fresh $\epsilon$ is spent only when post-processing cannot meet accuracy requirements.

\sysname{} supports five categories of query refinement
(Table~\ref{tab:reuse-categories}), each with its own reuse strategy and
privacy-cost implication; the detailed treatment is given in
\S\ref{sec:algos} and \S\ref{sec:reuse-pipeline}.

\subsection{System Overview}
\label{sec:overview-system}

\begin{figure}[t]
    \centering
    \includegraphics[width=\columnwidth]{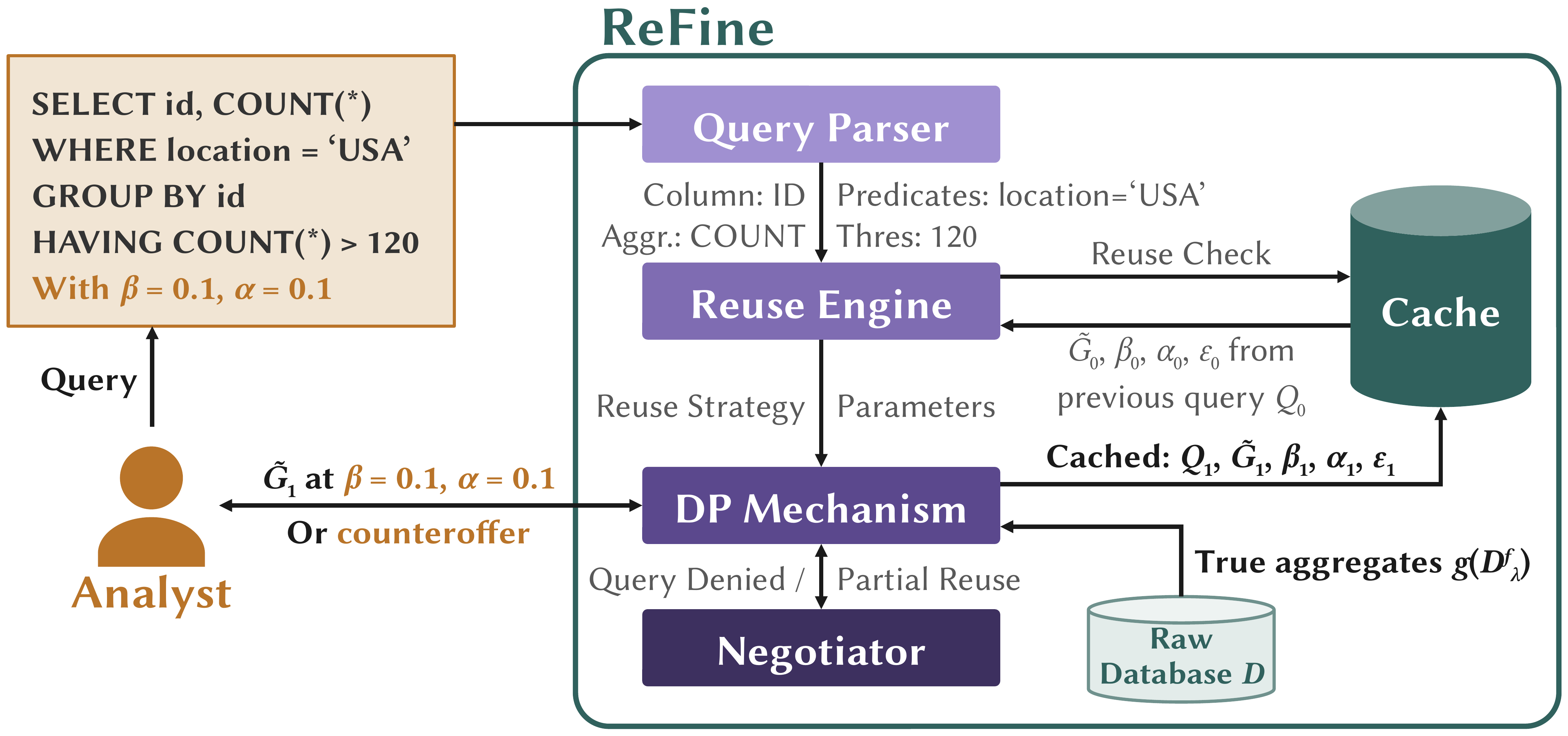}
    \caption{System overview of \sysname{}. Only the DP Mechanism accesses the raw database $D$.}
    \label{fig:system-overview}
\end{figure}

Figure~\ref{fig:system-overview} shows the end-to-end flow. \sysname{} processes each incoming query in three stages. First, the query is minimized into a set of atoms and a Boolean composition tree, and each atom is matched against the cache to identify the reusable substructures available to answer it. Second, a strategy-selection step chooses the combination of cached reuses and fresh executions that minimizes the predicted incremental privacy cost while respecting the requested $(\beta, \alpha)$ bounds. Third, the chosen strategy is executed: cached substructures are composed by post-processing at $\Delta\epsilon = 0$, and any residual atoms are answered from scratch by the underlying accuracy-first mechanism (\S\ref{sec:bg-primitives}). If the predicted or realized cost exceeds the remaining budget, the query is handed off to negotiation (\S\ref{sec:negotiation}). The reuse mechanisms are presented in \S\ref{sec:algos}, organized by the scope of cached state each draws on.

\sysname{} guarantees privacy over the entire interactive session rather than per answer: all outputs returned during a session (answers, cache-derived labels, denials, and negotiation offers) are jointly $\epsilon_{\text{tot}}$-DP, and every returned answer and every accepted negotiated alternative meet their requested bounds. Intuitively, reuse only post-processes already-released DP state, so fresh privacy cost is charged solely by one-shot mechanism executions, FPR-certification reruns, and bound refinements (\S\ref{sec:bg-primitives}). We state and prove this formally as Theorem~\ref{thm:reuse-correct}, once all reuse and negotiation mechanisms are defined.

\section{Cache Structure and Operations}
\label{sec:cache}

In this section, we present the cache structure and the cache operations that support a sequence of DS queries.

\subsection{Three-Layer Cache Graph}
\label{sec:cache-structure}

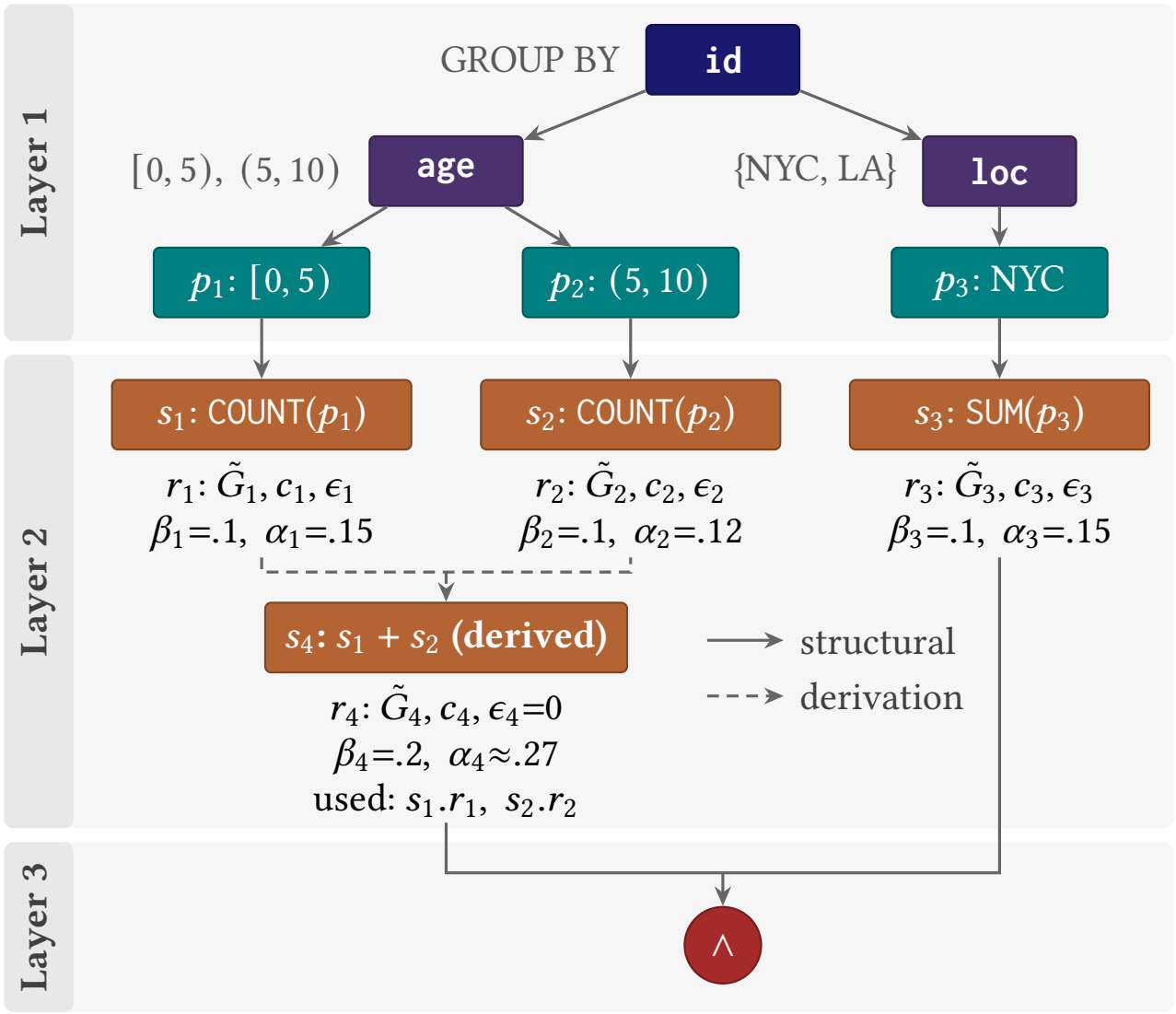
\begin{figure}[t]
  \centering
  \definecolor{cGroup}{RGB}{25,25,112}
  \definecolor{cCol}{RGB}{75,50,110}
  \definecolor{cPred}{RGB}{0,128,128}
  \definecolor{cScalar}{RGB}{180,100,50}
  \definecolor{cBool}{RGB}{165,42,42}
  \begin{tikzpicture}[
      x=1cm, y=1cm,
      >={Stealth[length=4pt,width=3.4pt]},
      every node/.style={font=\small},
      box/.style={rectangle, rounded corners=1.2pt, minimum height=0.5cm, inner xsep=4pt,
                  text=white, fill=#1, draw=#1!70!black, line width=0.4pt},
      groupnode/.style={box=cGroup, minimum width=1.1cm, font=\small\bfseries},
      colnode/.style={box=cCol, minimum width=1.1cm, font=\small\bfseries},
      prednode/.style={box=cPred, minimum width=1.55cm},
      scalarnode/.style={box=cScalar, minimum width=2.15cm},
      derivednode/.style={box=cScalar, minimum width=2.15cm, font=\small\bfseries},
      boolnode/.style={circle, fill=cBool, draw=cBool!70!black, line width=0.4pt, text=white,
                       minimum size=0.55cm, inner sep=0pt, font=\small\bfseries},
      note/.style={font=\small, text=black!65, inner sep=1pt},
      release/.style={font=\small, align=center, inner sep=1pt},
      edge/.style={->, line width=0.6pt, draw=black!60},
      derive/.style={edge, dash pattern=on 2.4pt off 1.6pt},
      band/.style={fill=black!3.5, rounded corners=2pt},
      strip/.style={fill=black!9, rounded corners=2pt},
      bandlabel/.style={rotate=90, font=\small\bfseries, text=black!75},
    ]
    \def\csXA{1.85} \def\csXB{4.5} \def\csXC{7.15} \def\csXAB{3.175} \def\csXR{5.1625}
    \def\csW{8.4}
 
    \node[groupnode] (gid) at (\csXR,-0.40) {\texttt{id}};
    \node[note, left=4pt of gid] {GROUP BY};
    \node[colnode] (age) at (\csXAB,-1.20) {\texttt{age}};
    \node[colnode] (loc) at (\csXC,-1.20) {\texttt{loc}};
    \node[note, left=4pt of age] {$[0,5),\,(5,10)$};
    \node[note, left=4pt of loc] {\{NYC, LA\}};
    \node[prednode] (p1) at (\csXA,-2.00) {$p_1$: $[0,5)$};
    \node[prednode] (p2) at (\csXB,-2.00) {$p_2$: $(5,10)$};
    \node[prednode] (p3) at (\csXC,-2.00) {$p_3$: NYC};
    \draw[edge] (gid) -- (age);
    \draw[edge] (gid) -- (loc);
    \draw[edge] (age) -- (p1);
    \draw[edge] (age) -- (p2);
    \draw[edge] (loc) -- (p3);
 
    \node[scalarnode] (s1) at (\csXA,-2.95) {$s_1$: \texttt{COUNT}($p_1$)};
    \node[scalarnode] (s2) at (\csXB,-2.95) {$s_2$: \texttt{COUNT}($p_2$)};
    \node[scalarnode] (s3) at (\csXC,-2.95) {$s_3$: \texttt{SUM}($p_3$)};
    \draw[edge] (p1) -- (s1);
    \draw[edge] (p2) -- (s2);
    \draw[edge] (p3) -- (s3);
    \node[release, below=1pt of s1] (r1) {$r_1$: $\tilde{G}_1, c_1, \epsilon_1$\\[-0.2ex]$\beta_1{=}.1,\ \alpha_1{=}.15$};
    \node[release, below=1pt of s2] (r2) {$r_2$: $\tilde{G}_2, c_2, \epsilon_2$\\[-0.2ex]$\beta_2{=}.1,\ \alpha_2{=}.12$};
    \node[release, below=1pt of s3] (r3) {$r_3$: $\tilde{G}_3, c_3, \epsilon_3$\\[-0.2ex]$\beta_3{=}.1,\ \alpha_3{=}.15$};
 
    \node[derivednode] (s4) at (\csXAB,-4.55) {$s_4$: $s_1 + s_2$ (derived)};
    \coordinate (m4) at (\csXAB,-4.08);
    \draw[derive,-] (r1.south) -- (r1.south |- m4) -- (r2.south |- m4) -- (r2.south);
    \draw[derive] (m4) -- (s4.north);
    \node[release, below=1pt of s4] (r4) {$r_4$: $\tilde{G}_4, c_4, \epsilon_4{=}0$\\[-0.2ex]$\beta_4{=}.2,\ \alpha_4{\approx}.27$\\[-0.2ex]used: $s_1.r_1,\ s_2.r_2$};
 
    \begin{scope}[shift={(5.05,-4.75)}]
      \draw[edge] (0,0.18) -- (0.55,0.18) node[note, right=2pt, text=black!75] {structural};
      \draw[derive] (0,-0.22) -- (0.55,-0.22) node[note, right=2pt, text=black!75] {derivation};
    \end{scope}
 
    \coordinate (m5) at (\csXR,-6.24);
    \node[boolnode] (and) at (\csXR,-6.76) {$\wedge$};
    \draw[edge,-] (r4.south) -- (r4.south |- m5) -- (r3.south |- m5) -- (r3.south);
    \draw[edge] (m5) -- (and.north);
 
    \begin{scope}[on background layer]
      \fill[band]  (0, 0.00) rectangle (\csW,-2.42);
      \fill[band]  (0,-2.52) rectangle (\csW,-5.92);
      \fill[band]  (0,-6.02) rectangle (\csW,-7.24);
      \fill[strip] (0, 0.00) rectangle (0.5,-2.42);
      \fill[strip] (0,-2.52) rectangle (0.5,-5.92);
      \fill[strip] (0,-6.02) rectangle (0.5,-7.24);
    \end{scope}
    \node[bandlabel] at (0.25,-1.21) {Layer 1};
    \node[bandlabel] at (0.25,-4.22) {Layer 2};
    \node[bandlabel] at (0.25,-6.63) {Layer 3};
  \end{tikzpicture}
  \caption{Cache structure example. Layer~1: GROUP BY node (\texttt{id}), column nodes (\texttt{age}, \texttt{loc}), and predicate nodes ($p_1$ to $p_3$). Layer~2: atomic and derived scalar nodes with releases. Layer~3: Boolean composition. Derived node $s_4 = s_1 + s_2$ has $\epsilon = 0$ (post-processing).}
  \label{fig:cache-structure}
\end{figure}

\sysname{} organizes prior releases as a three-layer graph (Figure~\ref{fig:cache-structure}) supporting lookup, insert, and eviction. The layers mirror the anatomy of a DS query, its WHERE predicates, its scalar aggregates, and its Boolean HAVING composition, so a new query can reuse cached state at the largest matching granularity, a whole composed release, an atomic scalar, or a predicate decomposition, rather than only on an exact-query match.

Formally, the cache is a graph $\mathcal{C} = (V, E, R)$: the nodes $V = V_G \cup V_C \cup V_P \cup V_S \cup V_B$ record the GROUP BY keys ($V_G$), WHERE columns ($V_C$), predicates ($V_P$), scalar aggregates ($V_S$), and Boolean compositions ($V_B$) of prior queries; the edges $E$ encode cross-layer derivability; and $R : V_S \to 2^{\mathcal{R}}$ maps each scalar node to its stored releases $r = (\tilde{G}, c, u, \beta, \alpha, \epsilon, \Delta g)$. We explain each node type next.
Each release records the noisy aggregates $\tilde{G}[\lambda]$ of its groups $\lambda$, the threshold $c$, the uncertainty half-width $u$, the achieved bounds $(\beta,\alpha)$, and the sensitivity $\Delta g$. Its cost $\epsilon$ accumulates along a chain of refinements and is zero for a derived release. Definition~\ref{def:session-budget} tracks session spending separately.

\stitle{Layer 1: Predicate Index.} 
This layer has three levels: (1) \emph{GROUP BY nodes} $V_G$ (atomic or composed), (2) \emph{column nodes} $V_C$ for WHERE columns linked to their parent GROUP BY, and (3) \emph{predicate nodes} $V_P$ storing intervals (numeric) or value sets (categorical) and likewise atomic or composed.

\stitle{Layer 2: Scalar Aggregates.}
\emph{Atomic scalar nodes} $s_i \in V_S$ correspond to (predicate, function) pairs with a list of releases at different $(c, \beta, \alpha, \epsilon)$. \emph{Derived scalar nodes} are linear combinations of atomic scalars, storing the derivation expression and the materialized release (Example~\ref{ex:cache-structure}).

\stitle{Layer 3: Boolean Composition.}
Boolean nodes $V_B$ encode the AND/OR structure of compound HAVING clauses and store composed releases from earlier complex queries. This layer lets a whole cached composition be reused: a sub-tree of a new query that matches a cached composed release reuses the composition directly.

\begin{example}
\label{ex:cache-structure}
Figure~\ref{fig:cache-structure} shows a cache built from prior queries over \texttt{GROUP BY id}. (1)~Layer~1: the GROUP BY node \texttt{id} has column nodes \texttt{age} and \texttt{loc}; \texttt{age} holds the predicate nodes $p_1{:}\,[0,5)$ and $p_2{:}\,(5,10)$, and \texttt{loc} holds $p_3{:}\,\text{NYC}$. (2)~Layer~2: each predicate carries an atomic scalar node with its releases: $s_1{:}\,\texttt{COUNT}(p_1)$, $s_2{:}\,\texttt{COUNT}(p_2)$, and $s_3{:}\,\texttt{SUM}(p_3)$, whose releases $r_1$ to $r_3$ record $(\tilde{G}, c, \beta, \alpha, \epsilon)$, omitting $u$ and $\Delta g$ for space. The derived scalar $s_4 = s_1 + s_2$ answers $\texttt{COUNT}(p_1 \cup p_2)$ by summing $r_1$ and $r_2$ ($\tilde{G}_4 = \tilde{G}_1 + \tilde{G}_2$, $u = u_1 + u_2$, $\beta = \beta_1 + \beta_2$); it is materialized at $\epsilon = 0$ because it only post-processes prior releases. (3)~Layer~3: the $\wedge$ node records the conjunction $\texttt{COUNT}(p_1 \cup p_2) > c_4 \wedge \texttt{SUM}(p_3) > c_3$, composing the derived release $r_4$ with $r_3$; a later query containing this sub-tree reuses the whole composition.
\end{example}

Note that Layer~1 is searched through a \emph{boundary registry}. Write a cached numeric predicate on column $\mathit{col}$ as an interval $p = [l, h)$ with start boundary $l$ and end boundary $h$. For each pair $(g, \mathit{col})$ of an aggregate function and a WHERE column (\eg (\texttt{COUNT}, \texttt{age})), the registry maps each start boundary to the cached predicates beginning there, sorted by end boundary farthest-first. Grouping by $g$ matches a query only against cached aggregates of the same function; indexing by $l$ retrieves the candidates beginning at a given point in $O(1)$; and taking the largest $h$ first covers the queried interval with the fewest cached predicates when it must be assembled from several (predicate decomposition, \S\ref{sec:algos}). If no cached predicate starts inside the queried interval, the search prunes immediately. For example, with cached \texttt{age} predicates $[0,5)$ and $(5,10)$, a query for $\texttt{age} \in [0,10)$ starts at $l = 0$, takes $[0,5)$, and continues from $5$. For categorical columns, predicates are value sets rather than intervals and matching tests set containment (\eg $\{\text{USA}\} \subseteq \{\text{USA}, \text{Canada}\}$).

\subsection{Lookup Operation}
\label{sec:cache-lookup}

Algorithm~\ref{alg:cache-algorithms} exposes the two key cache operations.

\stitle{Lookup Pipeline.} \textsc{Cache.Lookup} first parses the query into its GROUP BY key $\gamma$, its atoms $\mathcal{A}$, and its HAVING tree $B$ (line~2). If $\gamma$ has no node in the cache, nothing can be reused and the lookup returns $L_{\mathrm{fresh}}$, the result marking every atom fresh (lines~3 to~4). Otherwise each atom is matched in two steps: its WHERE predicate is located through the boundary registry, exactly or by decomposition (lines~7 to~8), and the surviving matches are kept only if Layer~2 holds releases for the atom's aggregate function (line~9); an atom failing either step is marked fresh. Finally, Layer~3 is checked for composed releases matching sub-trees of $B$ (line~11). Cost-based ranking among the returned candidates is left to \textsc{Reuse.OptStrategy} (\S\ref{sec:reuse-pipeline}), and \textsc{Cache.Insert} stores an admitted release in the same three-layer graph.

\stitle{Predicate Search.} %
A set of disjoint cached predicates whose union is exactly a target predicate is a \emph{tiling} of it. Line~7 collects exact tilings of the queried predicate $f$. Line~8 adds superset candidates: a cached predicate $p_s \supset f$ qualifies if its excess $p_s \setminus f$ can itself be tiled from the cache, so that $f$ is obtained by subtraction. Algorithm~\ref{alg:cache-algorithms} abstracts this search: lines~7 to~8 specify what the candidate set must contain, and the implementation computes it by a bounded depth-first traversal of the boundary registry, farthest-end first, stopping after the first $K$ candidates. Every candidate therefore answers the queried aggregate by adding or subtracting the matched cached aggregates, a linear combination with $\pm 1$ coefficients whose guarantees are established in \S\ref{sec:algos}.

\begin{algorithm}[t]
\caption{Cache Operation Algorithms}
\label{alg:cache-algorithms}
\begin{algorithmic}[1]
\REQUIRE Query $Q$, admitted release $r$, cache $\mathcal{C}$
\ENSURE Lookup result $L$ or updated cache $\mathcal{C}$
\STATE \textbf{function} \textsc{Cache.Lookup}$(Q,\mathcal{C})$
\STATE $(\gamma,\mathcal{A},B) \leftarrow \textsc{Parse}(Q)$
\IF{$\gamma \notin \mathcal{C}$}
    \RETURN $(\mathcal{A},B,L_{\mathrm{fresh}})$
\ENDIF
\FOR{each atom $Q_a=(f,g,c)\in\mathcal{A}$}
    \STATE $H \leftarrow$ exact cached predicate tilings of $f$
    \STATE $H \leftarrow H \cup \{p_s \setminus E : p_s \supset f,\ E \text{ tiles } p_s \setminus f\}$
    \STATE $L[a] \leftarrow$ aggregate-compatible releases induced by $H$ (or \textsc{Fresh} if none)
\ENDFOR
\STATE $L.\textit{subtrees} \leftarrow$ Layer~3 composed releases matching sub-trees of $B$
\RETURN $(\mathcal{A},B,L)$
\STATE \textbf{function} \textsc{Cache.Insert}$(r,\mathcal{C})$
\STATE $(\gamma,\mathcal{A},B) \leftarrow \textsc{Parse}(r.Q)$
\STATE update L1 predicate nodes and boundary registries for $\mathcal{A}$
\STATE update L2 scalar nodes with $r$ as fresh, derived, or tightened
\STATE update L3 Boolean node for $B$ if $r$ is composed
\RETURN $\mathcal{C}$
\end{algorithmic}
\end{algorithm}

\subsection{Insert and Eviction}
\label{sec:cache-insert}
An insert writes to the three layers according to how the release was produced. A \emph{fresh query} introduces structure the cache has not seen: Layer~1 registers its boundaries and creates the GROUP BY, column, and predicate nodes so that later lookups can match against them, exactly or by decomposition; Layer~2 stores the release $r_0$, the DP state that later queries post-process; and, if the HAVING clause is compound, Layer~3 records the composition so that a later query containing the same sub-tree reuses it whole. Each layer thus indexes the same release at a different granularity of future reuse. A \emph{derived} release, one computed at $\epsilon = 0$ by post-processing cached releases (\S\ref{sec:algos}), is inserted for two reasons: materializing it spares later queries from repeating the derivation search, and registering its composite predicate in Layer~1 (\eg $p_1 \cup p_2$ for $s_4$ in Example~\ref{ex:cache-structure}) makes the derived predicate directly matchable by later lookups. A \emph{tightened} release, the same aggregate refined to stricter $(u, \beta)$ at incremental privacy cost (\S\ref{sec:algos}), is appended to its scalar node rather than replacing the older releases: the older releases still answer looser requests at zero cost, and discarding usable DP state is the role of eviction, not insertion.

\stitle{Eviction.}\label{sec:cache-evict} Under memory pressure, \sysname{} evicts entries in increasing order of recomputation cost across four tiers: derived scalars (recomputable at $\Delta\epsilon = 0$), superseded releases on atomic scalars, atomic scalars, and Layer-1/3 metadata, draining the lowest non-empty tier in LRU order. Evicting an atomic scalar cascades to the dependent derived scalars and Layer-3 nodes that reference it, so its true cost includes this downstream loss; the tier ordering therefore discards cheaply-recomputable entries first and keeps atomic scalars (whose eviction forces re-execution at full $\epsilon$) longest. The penalty for eviction is quantified in Appendix~E.4. Speculative precomputation is not appropriate here, as it would spend irreversible $\epsilon$ on unrequested queries; eviction under data changes is future work, connecting to continual observation~\cite{dwork2014algorithmic}.

Eviction never refunds privacy budget. Algorithm~\ref{alg:query-processing} commits each charge before \textsc{Cache.Insert} (lines~13 and~15). The charge is zero for post-processing, $\epsilon_2-\epsilon_1$ for a RelaxPrivacy refinement, and the full cost for independent execution. Charges remain after eviction, failed certification, and declined offers.

\stitle{Accounting trace.} In Table~\ref{tab:example-session}, let both atoms have illustrative ratio $\kappa=\Delta g_i/u_i$ and no extra certification cost. The seed spends $2\kappa\ln10$, so $\epsilon_{\mathrm{rem}}=\epsilon_{\mathrm{tot}}-2\kappa\ln10$. Q1 spends another $2\kappa\ln2$, so $\epsilon_{\mathrm{rem}}=\epsilon_{\mathrm{tot}}-2\kappa\ln20$. Evicting an atomic scalar leaves $\epsilon_{\mathrm{rem}}$ unchanged. A later query that needs the evicted group re-executes and pays its own $\Delta\epsilon$, so $\epsilon_{\mathrm{rem}}=\epsilon_{\mathrm{tot}}-2\kappa\ln20-\Delta\epsilon$.

\stitle{Complexity.} Lookup performs one hash probe for the GROUP BY key, a registry traversal per atom that is cut off after $K$ candidates, and one pass over the HAVING tree, so a query with $|\mathcal{A}|$ atoms costs $O(|\mathcal{A}| \cdot K + |B|)$ registry operations, independent of the dataset size; insert and eviction touch a constant number of nodes per event (Appendix~B). Empirically, lookup remains sub-millisecond as the cache grows (\S\ref{sec:eval-overhead}).

\section{Reuse Categories}
\label{sec:algos}
We first recall the two prior mechanisms the reuse algorithms invoke as primitives (\S\ref{sec:bg-primitives}) and then describe five cases of reuse, which are categorized into three flavors: one cached release used directly (\S\ref{sec:reuse-same}), multiple cached releases via a multi-source mechanism (\S\ref{sec:reuse-cross}), or several mechanisms chained for one atom (\S\ref{sec:reuse-compound}); multi-atom composition (\S\ref{sec:reuse-multi-atom}) then assembles full-query answers. All proofs can be found in Appendix~C.

The five categories follow refinement patterns that the OLAP literature documents independently of caching~\cite{chaudhuri1997olap,rizzi2014cubeload}, as Table~\ref{tab:example-session} illustrates. They cover every single-parameter change, with C1 for accuracy bounds, C2 for thresholds, C3 for aggregates, C4 for filters, and C5 for Boolean operators. We have not measured how often each category occurs in real complex-DS sessions.

\subsection{Complex Query Primitives}
\label{sec:bg-primitives}

\sysname{}'s full dual FNR/FPR guarantees rely on four properties of the underlying mechanism: (1) reusable noisy aggregate state, (2) threshold-independent FNR bounds with additive symmetric noise, (3) FPR certification, and (4) gradual refinement.
Existing accuracy-first systems support different subsets of these properties, allowing \sysname{} to extend their capabilities with varying degrees of reuse support.
CacheDP~\cite{mazmudar2022cache} provides (1) and (4) through RelaxPrivacy. MIDE~\cite{ghayyur2022mide} supports (1) and (2) through TSLM, and (4) through its progressive variants, allowing \sysname{} to enable FNR-preserving cross-query reuse without FPR certification. APEx~\cite{ge2019apex} provides Laplace-based noisy counting results that could support threshold and algebraic reuse under its original margin-based accuracy guarantees, with appropriate adaptations to state exposure and privacy accounting. Our implementation instantiates all four properties using ProBE and RelaxPrivacy.

\stitle{ProBE: Complex DS Queries with Dual Guarantees.} \label{sec:bg-probe}
ProBE~\cite{lahjouji2024probe} achieves dual $(\beta, \alpha)$ guarantees in two phases.

\stitle{Phase 1: $\beta$ via budget apportionment}. After Boolean minimization, ProBE apportions $\beta$ across atomic sub-queries via Lagrange optimization, yielding $\beta_i = \Delta g_i \, \beta \prod_{x \neq i} u_x \,\big/\, \sum_{y=1}^{n} \prod_{x \neq y} (u_x \, o_y \, \Delta g_y)$, with $o_i$ the occurrence count and $u_i$ the uncertain region parameter.
Each sub-query is answered by the Threshold Shift Laplace Mechanism (TSLM)~\cite{ghayyur2022mide,Xiao0SD25one-sided}, which classifies a group by comparing its noisy aggregate $\tilde{G}_i$ to the threshold shifted down by $u_i$, at noise calibrated to
\begin{equation}
\label{eq:tslm-epsilon}
\epsilon_i = \frac{\Delta g_i \cdot \ln(1 / 2\beta_i)}{u_i} ,
\end{equation}
For $\eta_i\sim\mathrm{Lap}(b_i)$ with $b_i=\Delta g_i/\epsilon_i$, both tails satisfy $\Pr[\eta_i\leq-u_i]=\Pr[\eta_i\geq u_i]=\tfrac12 e^{-u_i/b_i}=\beta_i$. A false negative for a group with $g_i(D^f_\lambda)>c_i$ requires $\eta_i<-u_i$, so the rule $\mathbf{1}[\tilde{G}_i[\lambda]>c_i-u_i]$ has FNR at most $\beta_i$. Here $u_i$ is the half-width of the resulting uncertainty region $[c_i - 2u_i,\, c_i]$ near the threshold: groups falling outside it are classified within the $(\beta_i,\alpha_i)$ guarantee, those inside remain uncertain.

\stitle{Phase 2: $\alpha$ via uncertain region tightening}. %
ProBE estimates the FPR from the noisy aggregates by post-processing (estimator in Appendix~C). If the estimate exceeds the apportioned bound, ProBE tightens the uncertainty region, reruns TSLM on the affected groups, and checks again. The certification cost $\Delta\epsilon_\alpha$ sums all reruns, including those of denied queries, at full calibrated cost for independent reruns and at the cumulative-cost difference for RelaxPrivacy refinements.

ProBE adopts a $\beta$-first orientation, obtaining the FNR guarantee before refining the release to satisfy the FPR bound. This orientation is configurable: by mirroring the threshold shift and exchanging the lower- and upper-tail arguments, an FPR-prioritized application can apportion and enforce $\alpha$ first, followed by refinement for $\beta$. We use the $\beta$-first orientation throughout for consistency.
Three properties matter for \sysname{}: the $\beta$ bound is \emph{threshold-agnostic} (depends on $u_i,\beta_i$, not on $c$); the $\alpha$ bound is \emph{data-dependent} (its cost $\epsilon'$ is observable only after Phase~1 completes); and the per-atom bounds \emph{compose additively}, with $\mathrm{FNR} \le \sum_a \beta_a$ and $\mathrm{FPR} \le \sum_a \alpha_a$ under both conjunction and disjunction~\cite{lahjouji2024probe}. For instance, a FN on $Q_{a_1} \wedge Q_{a_2}$ requires a FN on at least one atom, so by a union bound its $\mathrm{FNR}$ is at most $\beta_{a_1} + \beta_{a_2}$; with $\beta_{a_1} = 0.03$ and $\beta_{a_2} = 0.05$, that is $0.08$. The FPR bounds and disjunction compose additively as well.

This additive bound is conservative, most visibly for conjunction FPR and disjunction FNR. We keep it for two reasons. The union bound needs no independence, so it remains valid when reuse correlates atom errors through RelaxPrivacy or shared cached scalars. Additivity also keeps calibration data-independent, since Eq.~\eqref{eq:tslm-epsilon} depends only on $\beta_i$ and $u_i$ at fixed sensitivity, which lets strategy selection and the pre-execution test predict cost. For conjunction FNR and disjunction FPR, the bound exceeds the independent-error value only by $\beta_{a_1}\beta_{a_2}$ and $\alpha_{a_1}\alpha_{a_2}$.

\stitle{RelaxPrivacy: Gradual Accuracy Refinement.}
\label{sec:bg-relax}
RelaxPrivacy~\cite{PrivacyRelax} refines an initial release $\tilde{G}_1$ at $\epsilon_1$ to a tighter $\tilde{G}_2$ at $\epsilon_2 > \epsilon_1$ using correlated noise: the original draw $Z_1$ is fixed and the refinement noise $Z_2$ is coupled conditional on $Z_1$. The joint output's privacy cost collapses to $\epsilon_2$ rather than $\epsilon_1 + \epsilon_2$. Intuitively, the tighter release reuses the original randomness, so it discloses nothing beyond a single release at $\epsilon_2$.
A refinement thus adds $\epsilon_2-\epsilon_1$ to the committed $\epsilon_1$, so the joint release is $\epsilon_2$-DP; Appendix~\ref{sec:appendix-proof-bound-tighten} gives the full analysis.

Each rule below states its preconditions, accuracy guarantee, and incremental charge. Planning predicts the $\beta$ cost and estimates the $\alpha$ cost from cached state, and execution charges every certification run, including failed ones.

\subsection{Reuse from a Single Cached Atom}
\label{sec:reuse-same}

\noindent\textbf{Bound Tightening (C1).}\label{sec:reuse-bounds} For tighter bounds $\beta_{t+1} < \beta_t$ on the same atom, \sysname{} applies RelaxPrivacy~\cite{PrivacyRelax,ghayyur2022mide} on the cached release via correlated noise.
C1 keeps the filter, aggregate, and threshold fixed. If only $\alpha$ tightens, C1 invokes Phase~2 alone. The total incremental charge is $\Delta\epsilon_\beta+\Delta\epsilon_\alpha$, and certification determines $\Delta\epsilon_\alpha$ during execution.

\begin{lemma}[Cached Bound Tightening]
\label{thm:bound-tighten}
Given a cached release with $(\tilde{G}_t, \beta_t, \epsilon_t)$ and a request for $\beta_{t+1} < \beta_t$, RelaxPrivacy produces $\tilde{G}_{t+1}$ with $\min(\alpha_{t+1}, \beta_{t+1})$-FNR guarantee at total cumulative cost $\epsilon_{t+1} = \Delta g \cdot \ln(1/2\min(\alpha_{t+1},\beta_{t+1})) / u$, i.e., an incremental cost of $\epsilon_{t+1} - \epsilon_{t}$ rather than $\epsilon_{t+1}$. The $\min(\alpha_{t+1},\beta_{t+1})$ arises because the FPR-certification step's lower-tail region clamps the effective FNR target to $\alpha_{t+1}$ when $\alpha_{t+1} < \beta_{t+1}$.
\end{lemma}

\noindent The $\min(\cdot,\cdot)$ form captures the edge case $\alpha_{t+1} < \beta_t$: Phase~2's lower-tail constraint $(-\infty, c - 2u]$ forces the effective FNR target to $\alpha_{t+1}$. Phase~2 cost $\Delta\epsilon_\alpha$ is observable only after execution. The lemma follows from the property of RelaxPrivacy~\cite{PrivacyRelax}. %

\begin{example}
\label{ex:bound-tightening}
Consider Table~\ref{tab:example-session}. For illustration, let the seed's COUNT and AVG atoms have equal calibration ratios $\Delta g_i/u_i=\kappa$, each at $\beta_i=0.05$, with no extra certification cost. Q1 requests a total $\beta=0.05$, and equal apportionment tightens each atom to $0.025$. The $\beta$ charge is $2\kappa\ln 2$. Phase~2 then certifies Q1's $\alpha=0.10$ at a data-dependent cost $\Delta\epsilon_\alpha$.
\end{example}

\noindent\textbf{Threshold Change (C2).}\label{sec:reuse-threshold} For a change from threshold $c$ to a new threshold $c'$ on the same atom, the $\beta$ guarantee transfers without re-execution; $\alpha$ must be re-checked.

\begin{lemma}[$\beta$ is Threshold-Agnostic]
\label{lem:beta-threshold}
Let $r = (\tilde{G}, c, u,\allowbreak \beta, \alpha, \epsilon, \Delta g)$ be a cached release for atom $(f, g, c)$ with $\beta$-FNR guarantee. For any threshold $c'$, the indicator decision $\mathbf{1}[\tilde{G} > c' - u]$ (using the cached release's own $u$), which returns $1$ for groups whose noisy aggregate exceeds the shifted threshold and $0$ otherwise, satisfies the same $\beta$-FNR guarantee.
\end{lemma}

The desired FPR $\alpha$ is threshold-dependent: shifting $c$ changes which groups fall in $[c' - 2u, c']$. \sysname{} re-runs Phase~2, ProBE's FPR-certification step (\S\ref{sec:bg-probe}), at $c'$ to enforce $\alpha$ at incremental cost $\Delta\epsilon_\alpha$ (zero if the cached release already meets $\alpha$ at $c'$).

\begin{example}
\label{ex:threshold}
After Q1, Q2 keeps $(\beta,\alpha)=(0.05,0.10)$ and changes the thresholds to $120$ and $55\mathrm{K}$. Lookup matches the same filters and aggregates, so both cached $0.025$-FNR bounds transfer at $\Delta\epsilon_\beta=0$. Phase~2 then certifies $\alpha$ at the new thresholds.
\end{example}

\subsection{Reuse from Multiple Cached Atoms}
\label{sec:reuse-cross}

When a new atom is a function of multiple cached releases, \sysname{} synthesizes the answer by post-processing: $\beta$-side at $\Delta\epsilon_\beta = 0$, $\alpha$ via one Phase~2 run on the combined release.

\noindent\textbf{Linear Combinations (C3).}\label{sec:reuse-lincomb-detail} A new aggregate may be expressible as $\tilde{G}_{\text{new}} = \sum_{i=1}^{k} a_i \tilde{G}_i$. Common cases are: AVG from SUM and COUNT (rewritten $\text{SUM} - c \cdot \text{COUNT} > 0$), ratios ($\text{SUM}_x - c \cdot \text{SUM}_y > 0$), sums of aggregates, and monotonic transforms ($a g + b > c'$ reducing to threshold change when $k=1$). Only linear forms qualify as they preserve additive, data-independent noise (sum of scaled Laplace variables); nonlinear operations (\eg ratios of noisy aggregates) produce data-dependent noise with no uniform tail bound.

\begin{theorem}[FNR Bound for Linear Combinations]
\label{thm:lincomb-fnr}
Given cached releases with FNR bounds $\beta_1, \ldots, \beta_k$ and uncertainty regions $u_1, \ldots, u_k$, the linear combination $\tilde{G}_{\text{new}} = \sum_{i=1}^{k} a_i \tilde{G}_i > c$ achieves $\text{FNR} \leq \sum_{i=1}^{k} \beta_i$ when the combined uncertainty region is $u = \sum_{i=1}^{k} |a_i| u_i$.
\end{theorem}

C3 requires all parent releases and an exact identity over the same groups. The parents' summed FNR must fit the target, and any parent that needs tightening is charged for it. Synthesis itself is free, and FPR certification costs $\Delta\epsilon_\alpha$.
For FPR enforcement, $\tilde{G}_{\text{new}} > c$ is treated as a single atomic query: Phase~2 runs on $\tilde{G}_{\text{new}}$ with $u = \sum |a_i| u_i$. The $\beta$ apportionment across parents is decided by strategy selection (\S\ref{sec:reuse-pipeline}).

\begin{example}
\label{ex:lincomb}
Cache holds $\tilde{G}_{\text{SUM}}$ for $\texttt{SUM(salary)}$ at $(\beta_1, u_1) = (0.04, u_1)$ and $\tilde{G}_{\text{COUNT}}$ for $\texttt{COUNT(*)}$ at $(\beta_2, u_2) = (0.04, u_2)$. For $\texttt{AVG(salary)} > 50\text{K}$ is equivalent to $ \texttt{SUM} - 50000 \cdot \texttt{COUNT} > 0$, we have $\tilde{G}_{\text{new}} = \tilde{G}_{\text{SUM}} - 50000 \tilde{G}_{\text{COUNT}}$ at $\Delta\epsilon_\beta = 0$, with FNR $\leq 0.08$ and $u = u_1 + 50000 u_2$. Then Phase~2 enforces $\alpha$.
In Table~\ref{tab:example-session}, Q4 is a sum of aggregates under C3. It reuses the cached \texttt{AVG(sal)} and adds fresh noise only for \texttt{AVG(bonus)}.
\end{example}

\noindent\textbf{Predicate Decomposition (C4).}\label{sec:reuse-predicate} When WHERE changes, \sysname{} expresses the new predicate as a set operation over cached ones. For additive functions (COUNT, SUM), row-set operations translate to linear combinations of cached aggregates, so Theorem~\ref{thm:lincomb-fnr} applies.

For single-column predicates, four cases are supported:
\begin{enumerate}
    \item \textbf{Equivalence:} $f' \equiv f_{\text{cached}}$ (e.g., $\text{age} < 10 \Leftrightarrow \neg(\text{age} \geq 10)$). Reuse directly.
    \item \textbf{Disjoint union:} $f' = f_1 \uplus f_2$ (e.g., $\text{age} < 10$ from cached $\text{age} \leq 5$ and $5 < \text{age} < 10$). $\text{COUNT}(f') = \text{COUNT}(f_1) + \text{COUNT}(f_2)$.
    \item \textbf{Union with overlap:} Via inclusion-exclusion: $\text{COUNT}(f_1 \cup f_2) = \text{COUNT}(f_1) + \text{COUNT}(f_2) - \text{COUNT}(f_1 \cap f_2)$. Requires the intersection cached.
    \item \textbf{Set difference:} $\text{COUNT}(f_1 \setminus f_2) = \text{COUNT}(f_1) - \text{COUNT}(f_1 \cap f_2)$. This also covers the superset case: when a cached predicate contains the target ($f_{\text{cached}} \supset f'$), the target is $f_{\text{cached}}$ minus the excess $f_{\text{cached}} \setminus f'$, provided that excess is itself decomposable from the cache.
\end{enumerate}

\begin{theorem}[Predicate Decomposition]
\label{thm:pred-decomp}
For an additive aggregate function $g$ (e.g., COUNT, SUM), any of the four predicate-set operations above (equivalence, disjoint union, union with overlap, set difference) over cached predicates can be written as a linear combination of cached aggregates with coefficients $a_i \in \{-1, +1\}$. Hence Theorem~\ref{thm:lincomb-fnr} applies with $\text{FNR} \leq \sum \beta_i$ and combined uncertainty region $u = \sum u_i$.
\end{theorem}

\begin{example}
\label{ex:pred-decomp}
Cache holds COUNT releases under the same GROUP BY: $\tilde{G}_1$ for $\{\text{age} \leq 5\}$ at $(0.05, u_1)$ and $\tilde{G}_2$ for $\{5 < \text{age} < 10\}$ at $(0.05, u_2)$. For $\texttt{COUNT}(\{\text{age} < 10\}) > 100$: since $\{\text{age} < 10\} = f_1 \uplus f_2$, $\tilde{G}_{\text{new}} = \tilde{G}_1 + \tilde{G}_2$ at $\Delta\epsilon_\beta = 0$ with FNR $\leq 0.10$ and $u = u_1 + u_2$; Phase~2 enforces $\alpha$ at $c = 100$.
In Table~\ref{tab:example-session}'s session, the cache holds no release for the complement filter \texttt{region}\,$\neq$\,\texttt{NE}, so both atoms of Q5 execute fresh.
\end{example}

\stitle{Multi-column predicates}. For WHERE spanning multiple columns (\eg $\text{age} < 5$ AND $\text{location} = \text{`US'}$), single-column decomposition is insufficient. \sysname{} uses \emph{factored decomposition} with four steps: (1) filter cached compounds by column signature, (2) classify columns as fixed or varying, (3) decompose each varying column independently, and (4) verify that the cross-product is cached. Missing cells trigger fresh execution. Practical use is limited to a few varying columns due to cross-product growth.
C4 requires the same groups and an exact row-set identity. It inherits C3's summed FNR bound and free synthesis. Tightening, certification, and fresh execution of missing cells are charged separately.

\subsection{Compound Reuse}
\label{sec:reuse-compound}

A compound reuse on atom $Q_a$ is a chain $m_1, \ldots, m_k$ ($k \geq 2$) of mechanisms above, where each $m_i$'s output feeds $m_{i+1}$. The per-category preconditions ensure each step is well-formed (\eg bound tightening preserves $(f, g, c)$, valid input for threshold change). Per-mechanism guarantees compose: the final release inherits the bound of $m_k$. Cost and construction are described in \S\ref{sec:reuse-algorithm}.

\begin{example}
\label{ex:compound}
Suppose only the seed is cached when Q2 arrives. Q2 then chains Q1's tightening with its own threshold change, and each step meets its preconditions. The final FNR bound is $0.05$ at a charge of $2\kappa\ln2+\Delta\epsilon_\alpha$. Post-processing adds nothing, and each executed refinement is charged once.
\end{example}

\subsection{Multi-atom Reuse}
\label{sec:reuse-multi-atom}

For queries with multiple atoms, each atom $Q_a \in \mathcal{A}$ is answered independently by a single-atom mechanism (or fresh execution) at its apportioned $(\beta_a, \alpha_a)$, and the query-level release is the Boolean composition over $B$. The composed bounds follow ProBE's conjunction/disjunction rules: $\beta \leq \sum_a \beta_a$ and $\alpha \leq \sum_a \alpha_a$~\cite[Thm 4.2--4.5]{lahjouji2024probe}. Apportionment is decided by \S\ref{sec:reuse-algorithm}.
Multi-atom reuse requires every atom to be covered over compatible groups, with $\sum_a\beta_a\leq\beta$ and $\sum_a\alpha_a\leq\alpha$. The total charge is the sum of the fresh execution, refinement, and certification costs, and the Boolean composition itself is free.

\noindent\textbf{Logical Reuse (C5)}.
\label{sec:reuse-logical}
When a new query reuses the same atoms as a cached query under different Boolean operators (\eg cached $A \wedge B$ becomes $A \vee B$), \sysname{} recomposes the cached atom-level releases under the new operator. The $\beta$ bound follows from ProBE's conjunction/disjunction FNR composition~\cite[Thm 4.2--4.5]{lahjouji2024probe}, both giving $\beta_{Q'} \leq \sum_a \beta_a$. If the cached atoms' $\beta$ sum fits the request, Phase~1 cost is zero; otherwise \S\ref{sec:reuse-algorithm} tightens one or more atoms via RelaxPrivacy. Phase~2 runs on the recomposed release to certify $\alpha$.

\begin{example}
\label{ex:logical}
Q3 recomposes Q2's atoms with OR. Their $\beta$ bounds are $0.025$ each, so the sum $0.05$ fits Q3 and $\Delta\epsilon_\beta=0$. Phase~2 then certifies $\alpha$ on the recomposed release, and the recomposition is free when the cached $\alpha$ bounds already sum to at most $0.10$.
\end{example}

\section{Reuse Algorithm}
\label{sec:reuse-algorithm}

This section presents how \sysname{} processes a query by reusing the information stored in the cache. Given a new query, 
\sysname{} calls the function \textsc{Cache.Lookup} (Algorithm~\ref{alg:cache-algorithms}) to identify possible reusable atoms and substructures. As there can be multiple plans to answer the query, \sysname{} first materializes these candidate plans and then selects the optimal plan with the minimal privacy cost. %

\subsection{Materializing Reuse Candidates}
\label{sec:reuse-materialize-sub}

Given an atom query $Q_a$, we define a \emph{reuse plan} $p$ as a single way to answer $Q_a$ from cached state. This plan includes (1) the cached releases it draws on, denoted by $p.\mathcal{R}_0$, 
and (2) which reuse mechanisms described in \S\ref{sec:algos} it applies, as a set of Boolean flags including $p.\text{tighten}$ and $p.\text{shift}$, $p.\text{lincomb}$ and $p.\text{decomp}$. When all flags are false, the plan reuses one cached release directly. With several flags set to true, it chains those mechanisms on the same atom (\S\ref{sec:reuse-compound}). 
Let $P_a$ be the set of all candidate plans for this atom query $Q_a$. 

A query can also be answered above the atom level: when the cache holds a \emph{composed} release for a sub-tree of the HAVING clause $B$ (a previously answered conjunction or disjunction), that whole release can be reused at once. Let $S$ denote the set of these \emph{substructure plans}, each covering several atoms under its subtree (\S\ref{sec:reuse-multi-atom}). 

The per-atom sets $\{P_a\}$ and the substructure set $S$ together form the candidate space $M=(\{P_a\},S)$. We use the function \textsc{Reuse.Materialize()} to denote this step and detail the process in Algorithm~3 (Appendix~A.1). 

\begin{example}
\label{ex:cascade}
For Table~\ref{tab:example-session}'s Q1, lookup matches the seed's filters, aggregates, and thresholds. Each atom plan has \textit{decomp}, \textit{lincomb}, and \textit{shift} set to false, and strategy selection decides \textit{tighten}.
Since only the seed's atom releases were cached, $S$ is empty.
Q2 sets \textit{shift}, and Q3 changes the Boolean composition. Q4 combines the cached salary release with a fresh bonus release. Q5 executes its atoms fresh because the cache lacks its row-set components.
\end{example}

\subsection{Strategy Cost and Selection}
\label{sec:reuse-pipeline}

Next, we define a \emph{strategy} that chooses from the candidate space $M=(\{P_a\},S)$ a non-overlapping set of plans that covers every atom %
and apportions the query's $\beta$ across them. 

\stitle{Strategy}. A strategy $\sigma$ is (i)~a set of plans from $M$ partitioning the set of atoms in the query $\mathcal{A}$, (ii)~a subset of plans $K$ used at their \emph{original $\beta$}, denoted by $\beta_{og}$, and (iii)~an apportionment $\{\beta_p\}$ with $\beta_p = \beta_{og}(p)$ for a plan $p \in K$ and $\sum_p \beta_p \leq \beta$. Plans not in $K$ have $p.\textit{tighten}$ set with target $\beta_p$. The original $\beta$ is what the plan delivers from cache before tightening. %

\stitle{$\beta$-cost}. The privacy budget consumed to meet each plan's $\beta_p$. %
When $p \in K$, the cost is $0$ for pure-cache plans (post-processing only) and $\Delta g_a \ln(1/2\beta_{og}) / u_a$ for Fresh-only plans. When $p \notin K$, we add the cost of the refinement primitive (RelaxPrivacy) $\epsilon(\beta_p) - \epsilon(\beta_{og})$ (Lemma~\ref{thm:bound-tighten}). Note that this $\beta$-cost is data-independent.

\stitle{$\alpha$-cost}. The privacy budget cost of the FPR-certification step (ProBE Phase~2) when realized FPR exceeds $\alpha$. This cost is data-dependent in general. Plans whose $\tilde{G}$ is cached or post-processed from cached aggregates (threshold change, substructure with all cached components, lincomb with all cached parents) admit upfront prediction via ProBE's FP-estimation~\cite{lahjouji2024probe} on the cached $\tilde{G}$: locate $u_{opt}$ meeting $\alpha$ and compute $\Delta g \ln(1/2\beta_s) / u_{opt}$, where $\beta_s$ is the $\beta$ apportioned to the plan. Plans with Fresh or RelaxPrivacy components are ranked by $\beta$-cost alone.

\stitle{Strategy Selection}. 
We first enumerate the candidate plan partitions. A partition chooses a set of non-overlapping substructure plans from $S$; each atom that these do not cover is answered by one plan chosen from its candidate set $P_a$, so every atom is covered exactly once.
Then, we choose which plans are pinned at their original bounds and which are tightened: we reject any pinned set $K$ with $\sum_{p \in K}\beta_{og}(p) > \beta$ and apportion the remaining $\beta$ via ProBE's Lagrangian apportionment (\S\ref{sec:bg-probe}). Last, we add the data-independent $\beta$-cost and any predictable $\alpha$-certification cost and keep the cheapest feasible strategy. We denote this function by \textsc{Reuse.OptStrategy()}, detailed in Algorithm~5 (Appendix~A.1).

\begin{example}
\label{ex:apportion}
\label{ex:pipeline}
Three atoms $\{a_1, a_2, a_3\}$ previously answered at $\beta = 0.1$ with $\beta_i = (0.04, 0.04, 0.02)$, $S = \emptyset$. For new $\beta' = 0.035$, consider $K = \{a_1, a_3\}$, as it has $\sum \beta_i = 0.06 > 0.035$, it is infeasible.  Consider $K = \{a_3\}$, it pins $a_3$ at $0.02$ and Lagrange-apportions $0.015$ across $a_1$ and $a_2$.
\end{example}

\begin{example}
\label{ex:session-selection}
For Q1, take Example~\ref{ex:cascade}'s partition and Example~\ref{ex:bound-tightening}'s equal ratios. Pinning both atoms needs $0.10>0.05$, and pinning one leaves no allowance for the other. Hence $K=\emptyset$, and both atoms tighten to $0.025$ at a cost of $2\kappa\ln2\approx1.386\kappa$, compared with $2\kappa\ln20\approx5.991\kappa$ for independent execution. Q2 then pins both bounds and sets only \textit{shift}, so its $\beta$ cost is zero and its $\alpha$ cost can be estimated from the cache. If admission fails, the query moves to negotiation (\S\ref{sec:neg-bound}).
\end{example}

The number of strategies enumerated is worst-case $O(2^{|S|} \prod_a |P_a| \cdot 2^{|\mathcal{A}|})$, but in practice $|S|, |P_a| \leq 3$ and $|\mathcal{A}| \leq 6$, so only a few thousand are examined; two prunings cut this further, as \sysname{} skips infeasible pinned sets and enumerates strategies cheapest-first to terminate early.

\section{Privacy Negotiation}
\label{sec:negotiation}

When a query cannot be answered at the requested $(\beta_t, \alpha_t)$, \sysname{} proposes a relaxed alternative rather than denying outright. The analyst sees only $(\beta, \alpha)$ bounds, so negotiation translates privacy constraints into quality tradeoffs. Two triggers are possible: %
(1)~\emph{pre-execution} budget exhaustion, when the data-independent test $\epsilon_{\max} > \epsilon_{\text{rem}}$ blocks the query before it runs and the counter-offer is derived from cached state at $\Delta\epsilon = 0$; (2)~\emph{post-execution} bound miss, when the committed answer $\textit{ans}$ fails $(\beta_t, \alpha_t)$ and the counter-offer is post-processing of $\textit{ans}$. A counter-offer $(\beta', \alpha') \succeq (\beta_t, \alpha_t)$ relaxes the request, meaning no tighter on either bound ($\beta' \geq \beta_t$ and $\alpha' \geq \alpha_t$); the analyst's accept or decline is post-processing.

\subsection{Negotiation Protocol}
\label{sec:neg-protocol}
Negotiation assembles a counter-offer from two branches, pooled into a ranked set $\mathcal{N}$ of alternatives and returned to the analyst. The \emph{bound-based} branch %
relaxes the $(\beta, \alpha)$ bounds on the analyst's own filter $f$; it applies when a release over $f$ exists but cannot meet the request within $\epsilon_{\text{rem}}$. The \emph{coverage-based} branch 
reuses cached releases over related filters or aggregates whose group classifications still hold for the request. The branches are not exclusive. \sysname{} ranks the pooled offers %
by minimizing $d=|\beta'-\beta_t|+|\alpha'-\alpha_t|$ subject to $(\beta',\alpha')\succeq(\beta_t,\alpha_t)$, certified FNR and FPR at those bounds, and $\Delta\epsilon\leq\epsilon_{\mathrm{rem}}$ (Eq.~\eqref{eq:negotiation-opt}), while preferring offers that preserve the analyst's own atom $Q_a$, since an offer over a different filter or aggregate answers a different question. The analyst may accept any alternative, combine several (\eg a bound-relaxed offer over $f$ together with a coverage offer that settles a subset of groups), or end the session $\mathcal{S}$.
We summarize the protocol in Algorithm~6 in Appendix~A.2.

\subsection{Bound-Based Negotiation}
\label{sec:neg-bound}
When a release over the analyst's filter exists at recorded cost $\epsilon_1$ but $\epsilon_{\max} > \epsilon_{\text{rem}}$, \sysname{} reports the best $(\beta', \alpha') \succeq (\beta_t, \alpha_t)$ reachable by spending at most $\epsilon_{\text{rem}}$ incrementally on that cached release. The two bounds behave differently. Since the $\beta$ bound is data-independent, we leverage RelaxPrivacy (Lemma~\ref{thm:bound-tighten}) to lift the cached release to cumulative cost $\epsilon_1 + \epsilon_{\text{rem}}$ for an incremental spend of $\epsilon_{\text{rem}}$. Because $\epsilon = \Delta g \ln(1/2\beta)/u$ (Eq.~\eqref{eq:tslm-epsilon}) is monotone in $\beta$, the tightest reachable $\beta' = \tfrac{1}{2} e^{-(\epsilon_1 + \epsilon_{\text{rem}}) u / \Delta g}$ follows in closed form. On the contrary, the $\alpha$ bound is data-dependent: when the cached release already meets the requested $\beta$, \sysname{} predicts $\alpha'$ upfront by running ProBE's FP estimation on the cached $\tilde{G}$ (the $\alpha$-cost prediction of \S\ref{sec:reuse-pipeline}) at $\Delta\epsilon = 0$; otherwise $\beta$ must first be tightened, and the resulting $\alpha'$ is an estimate confirmed only on execution. \sysname{} returns the reachable $(\beta', \alpha')$ closest to the request; in a decision-support session the FNR bound is usually the hard constraint, so the offer typically holds $\beta$ and relaxes $\alpha$. Under the post-execution trigger no further budget is spent: the offer is post-processing of the committed $\textit{ans}$, returned at $\Delta\epsilon = 0$. The offer is phrased as quality bounds, never privacy parameters, \eg ``Your requested $(\beta, \alpha) = (0.005, 0.05)$ is not achievable. Best available: $(\beta, \alpha) \approx (0.005, 0.074)$.''

\begin{example}
\label{ex:negotiation}
The tightest query of our drill-down evaluation session (\S\ref{sec:eval-negotiation}) requests $(\beta, \alpha) = (0.005, 0.05)$; certifying $\alpha$ within the per-query cap $\epsilon_{\max} = 9$ frequently fails. Without negotiation such queries are denied; with negotiation, \sysname{} holds $\beta$ at $0.005$ and relaxes $\alpha$ to an average of $0.074$ ($1.48\times$), admitting every query.

For the closed form, continue the session after Q2 with both atoms at cumulative cost $\kappa\ln20$. A request for $(\beta,\alpha)=(0.025,0.10)$ needs another $2\kappa\ln2$, but only $\epsilon_{\mathrm{rem}}=\kappa\ln2$ remains, split equally between the atoms. The closed form then gives a total $\beta'=0.05e^{-\ln2/2}\approx0.0354$. If post-processing of the cached state also certifies $\alpha'=0.10$, the offer $(0.0354, 0.10)$ lies at distance $d\approx0.0104$ from the request.
\end{example}

\subsection{Coverage-Based Negotiation}
\label{sec:neg-coverage}
When the cache covers part of the query, \sysname{} hands the analyst the groups whose classification is already settled at $\Delta\epsilon = 0$.

\noindent\textbf{Group Resolution.} A group $\lambda$ is \emph{resolved} by a cached release if its $(\beta,\alpha)$ guarantee places the true aggregate on one side of threshold $c$: \emph{resolved-above} when it exceeds $c$, and \emph{resolved-below} otherwise. Groups left in ProBE's uncertain region near $c$ are \emph{unresolved} and need fresh Phase~2 noise. A resolved label transfers to a new query at no privacy cost when monotonicity or an aggregate ordering proves that the true aggregate remains on the same side of $c$. Coverage-based negotiation reports all transferable labels and executes only the unresolved residual. Under the pre-execution trigger, this smaller residual can reduce the re-apportioned $\beta$ cost enough to fit $\epsilon_{\text{rem}}$.

\noindent\textbf{Filter Change.} When only the filter changes, transfer follows from monotonicity in filter scope. For COUNT, MAX, and non-negative SUM, widening the filter can only increase the aggregate, so resolved-above labels survive widening; narrowing can only decrease it, so resolved-below labels survive narrowing. MIN has the opposite direction, and AVG has no monotone direction in general. Table~7 (Appendix~F) gives the full grid; the $<c$ case mirrors it.

\noindent \textbf{Aggregate Change.} When the filter is fixed but the aggregate changes, transfer follows from orderings over the same rows, such as $\text{MIN}\le\text{AVG}\le\text{MAX}$, $\text{COUNT}(*)\ge\text{COUNT}(\textsc{distinct})$, and $\text{SUM}\ge\text{MAX}$ on non-negative data. A cached aggregate transfers its label when it bounds the requested aggregate from the needed side: for example, a cached MAX resolved-below also resolves AVG below, while a cached MIN resolved-above resolves AVG above. Algebraically combinable aggregates, such as SUM and COUNT for AVG via $\text{SUM}-c\cdot\text{COUNT}>0$, instead use the linear-combination mechanism (\S\ref{sec:reuse-lincomb-detail}) and then fall through to bound-based negotiation. Table~8 (Appendix~F) gives the full grid.

\begin{example}
\label{ex:coverage}
The cache holds $\texttt{CNT(*)} > 100$ over filter \texttt{age\,<\,40}; over a GROUP~BY of $60$ groups it resolves $40$, of which $25$ are resolved-above the threshold and $15$ resolved-below. The analyst reissues the same query over the wider filter \texttt{age\,<\,60}, but the budget is exhausted. Widening only adds rows, so it can raise a count but never lower one: the $25$ resolved-above groups stay above $c$ and transfer at $\Delta\epsilon = 0$, while the $15$ resolved-below labels may now cross $c$ and do not. \sysname{} returns the $25$ resolved-above groups immediately and offers a bound-relaxed execution for the remaining $35$ (the $15$ no-longer-safe plus the $20$ originally unresolved).
\end{example}

\section{End-to-end Guarantees}\label{sec:end-to-end}

We summarize the query processing loop in Algorithm~\ref{alg:query-processing} to realize the three stages of Figure~\ref{fig:system-overview}. For each query $(Q_t,\beta_t,\alpha_t)$ received, \emph{Stage~1 (matching)} calls \textsc{Cache.Lookup} to expose the cached candidates $(\mathcal{A},B,L)$ for the query's atoms (line~4). \emph{Stage~2 (selection)} turns those candidates into the candidate space $M$ with \textsc{Reuse.Materialize} (line~5) and picks the cheapest feasible strategy $\sigma$ with \textsc{Reuse.OptStrategy} (line~6), then refines $\sigma$'s $\beta$ apportionment (line~7). If $\sigma$ needs fresh privacy but the per-query cap exceeds the remaining budget (line~8), the query is routed to negotiation before any cost is spent (lines~9 to~10). \emph{Stage~3 (execution)} runs the $\beta$-side of $\sigma$, reusing cached releases by post-processing and running ProBE only on fresh atoms (line~12), and immediately commits its cost $\Delta\epsilon_\beta$ to the budget (line~13). It then certifies the FPR bound with a Phase~2 run (line~14) and commits $\Delta\epsilon_\alpha$ (line~15). If both bounds hold the release is cached (line~17); otherwise negotiation proposes a relaxed alternative over the committed answer (lines~19 to~20). Budgeting follows a \emph{commit-and-account} rule: the pre-execution test at line~8 uses the data-independent cap $\epsilon_{\max}$, and once a fresh execution runs its cost is charged whether or not the answer is admitted, so cumulative session cost is bounded by sequential composition of all committed $\Delta\epsilon$.
\textsc{Reuse.RefineBeta} finalizes $\sigma$'s $\beta$-apportionment, \textsc{Reuse.ExecuteBeta} executes it, \textsc{Reuse.RefineAlpha} certifies FPR (\S\ref{sec:bg-probe}); $T$ accumulates the returned outputs.

Algorithm~\ref{alg:query-processing} instantiates the $\beta$-first orientation. An $\alpha$-first deployment mirrors this control flow, with $\alpha$-side apportionment and execution preceding $\beta$-side certification.

\begin{algorithm}[t]
\caption{Query Processing with \sysname{}}
\label{alg:query-processing}
\begin{algorithmic}[1]
\REQUIRE Analyst query stream $\mathcal{S}$, cache $\mathcal{C}$, session budget $\epsilon_{\text{tot}}$, per-query cap $\epsilon_{\max}$
\STATE $\epsilon_{\text{rem}} \leftarrow \epsilon_{\text{tot}}$; $T \leftarrow \emptyset$
\REPEAT
    \STATE analyst sends $(Q_t, \beta_t, \alpha_t)$
    \STATE $(\mathcal{A}, B, L) \leftarrow \textsc{Cache.Lookup}(Q_t, \mathcal{C})$
    \STATE $M \leftarrow \textsc{Reuse.Materialize}(Q_t, \mathcal{A}, B, L, \mathcal{C})$
    \STATE $\sigma \leftarrow \textsc{Reuse.OptStrategy}(M, B, \beta_t, \alpha_t)$
    \STATE $(\sigma_\beta, \widehat{\Delta\epsilon}_\beta) \leftarrow \textsc{Reuse.RefineBeta}(\sigma, \beta_t, \epsilon_{\max})$
    \IF{$\sigma_\beta$ needs fresh privacy and $\epsilon_{\max} > \epsilon_{\text{rem}}$}
        \STATE $N \leftarrow \textsc{Negotiate}(Q_t, \epsilon_{\max}, \epsilon_{\text{rem}}, \emptyset)$
        \STATE $T \leftarrow T \cup$ (accepted offer in $N$, or \textsc{Reject}$(Q_t)$); \textbf{continue}
    \ENDIF
    \STATE $(r_\beta, \Delta\epsilon_\beta) \leftarrow \textsc{Reuse.ExecuteBeta}(\sigma_\beta, \epsilon_{\max})$
    \STATE $\epsilon_{\text{rem}} \leftarrow \epsilon_{\text{rem}} - \Delta\epsilon_\beta$ \hfill $\triangleright$ commit $\beta$-side cost
    \STATE $(r, \Delta\epsilon_\alpha, \textit{ok}) \leftarrow \textsc{Reuse.RefineAlpha}(r_\beta, \alpha_t, \epsilon_{\text{rem}})$
    \STATE $\epsilon_{\text{rem}} \leftarrow \epsilon_{\text{rem}} - \Delta\epsilon_\alpha$
    \IF{\textit{ok}}
        \STATE \textsc{Cache.Insert}$(r, \mathcal{C})$; $T \leftarrow T \cup \{r\}$
    \ELSE
        \STATE $N \leftarrow \textsc{Negotiate}(Q_t, \epsilon_{\max}, \epsilon_{\text{rem}}, r)$
        \STATE $T \leftarrow T \cup$ (accepted offer in $N$, or \textsc{Reject}$(Q_t)$)
    \ENDIF
\UNTIL{no more queries are sent by the analyst}
\end{algorithmic}
\end{algorithm}

\begin{theorem}[End-to-End Privacy and Utility]
\label{thm:reuse-correct}
Under the stated ProBE and RelaxPrivacy primitive guarantees, for any adaptively chosen session $\mathcal{S}$ processed by \sysname{} with session budget $\epsilon_{\text{tot}}$, the outputs returned during $\mathcal{S}$ (every answer, cache-derived label, denial, negotiation offer, and accepted alternative) are jointly $\epsilon_{\text{tot}}$-DP. Moreover, every answer returned at requested bounds $(\beta_t,\alpha_t)$ satisfies those bounds, and every accepted negotiated alternative satisfies its advertised relaxed bounds $(\beta',\alpha')$.
\end{theorem}

Reuse changes how already released DP state is post-processed, but not what is charged to the session. Cache lookup, strategy selection, pure-cache derivations, denials, and negotiation over committed answers add no privacy cost by post-processing. Fresh ProBE executions, Phase~2 reruns, and RelaxPrivacy refinements contribute their committed $\Delta\epsilon$ increments; the data-independent admission test and unconditional commitment rule keep their sum within $\epsilon_{\text{tot}}$. We provide the full proof in Appendix~C.5.

\section{Evaluation}
\label{sec:eval}

We evaluate \sysname{} on three real-world datasets to answer the following:
\textbf{RQ1:} How much cumulative privacy does \sysname{} save over independent query answering?
\textbf{RQ2:} How many more queries can analysts complete under a fixed privacy budget?
\textbf{RQ3:} Which reuse strategies are most effective across different session types?
\textbf{RQ4:} How effective is the negotiation mechanism at avoiding query denials?
 \textbf{RQ5:} What is the overhead of cache operations?

\subsection{Experimental Setup}
\label{sec:eval-setup}

\stitle{Datasets}. Table~4 in Appendix~D summarizes the dataset attributes and group spaces. \textbf{NYCTaxi}~\cite{nytaxi}: ${\sim}3$M trip records (March 2020); analyst is a transportation authority investigating fare, tip, and congestion patterns. \textbf{UCI Occupancy}~\cite{mehrotra2016tippers}: 5M records across 24 UC Irvine buildings (April to May 2019); analyst is a building manager monitoring usage. \textbf{Turkish Sales}~\cite{turkishsales}: 1.2M retail transactions (2017); analyst tracks sales and retention. Thresholds use Z-score outlier detection~\cite{lahjouji2024probe}.

\stitle{Session patterns}. Our four patterns are constructed because, to our knowledge, no public trace of interactive DP sessions exists. Patterns A, B, and D follow refinement archetypes documented in OLAP~\cite{chaudhuri1997olap,rizzi2014cubeload}, and Pattern C samples random change types to probe unstructured exploration. Generating realistic synthetic workloads remains an open problem~\cite{lao2026sqlbarber,li2026workloadweaver}. Together the patterns exercise every reuse category of \S\ref{sec:algos}. We describe each pattern below and provide the full query-by-query specification in Table~5 of Appendix~D. Pattern~A (\emph{Drill-and-Tighten}) fixes a question and sharpens it, tightening $(\beta, \alpha)$ from $(0.10, 0.20)$ to $(0.005, 0.05)$ over six steps and then shifting thresholds by $\times 1.10, 1.15, 1.20$. Pattern~B (\emph{Exploratory Branching}) pivots to new atoms, derives linear combinations of prior metrics, and builds conjunctions. Pattern~C (\emph{Unstructured}) samples 15 queries from a change-type distribution ($30\%$ threshold, $20\%$ bound tightening, $20\%$ new atom, $15\%$ logical, $15\%$ lincomb) applied to randomly chosen prior queries. Pattern~D (\emph{KPI}) reports over four dataset-specific KPIs combined via AND/OR. All four run on all three datasets, and each includes ${\approx}20\%$ verbatim repeats so the Exact-Match baseline defined below is meaningful.

\stitle{Algorithms}. We compare \sysname{} against two baselines and one ablation. \textbf{Independent} is unmodified ProBE~\cite{lahjouji2024probe}: every query is answered from scratch and privacy cost is composed sequentially, giving the no-reuse lower bound. \textbf{Exact-Match} adds a cache but reuses a release only when a new query is structurally identical to a cached one at the same or looser $(\beta, \alpha)$, capturing the savings available from naive memoization alone. \textbf{\sysname{}} is the full framework with all five reuse categories. Finally, for the budget and negotiation questions (RQ2 and RQ4) we add \textbf{\sysname{}-NoNegot}, which disables negotiation, so we can isolate the contribution of the negotiation protocol from that of reuse.

\stitle{Parameters}. Pattern~A tightens $(\beta, \alpha)$ from $(0.10, 0.20)$ to $(0.005, 0.05)$; B/C/D use $(0.05, 0.15)$. initial uncertainty half-width $u_0 = 30\%$ of data range; per-query cap $\epsilon_{\max} = 9$ (RQ1 is uncapped; RQ2 sweeps $\epsilon_{\text{tot}}$); negotiation admits up to $2\times$ relaxation of $\alpha$. Each configuration runs 100 times; we report means.

\stitle{Metrics}. Per-query cumulative and incremental $\epsilon$, empirical FNR/FPR, reuse category, lookup/insert latency, and negotiation outcomes.

\subsection{Results}
\label{sec:eval-results}
\subsubsection{Privacy Savings (RQ1)}
\label{sec:eval-privacy}
\begin{figure*}[t]
    \centering
    \includegraphics[width=\linewidth]{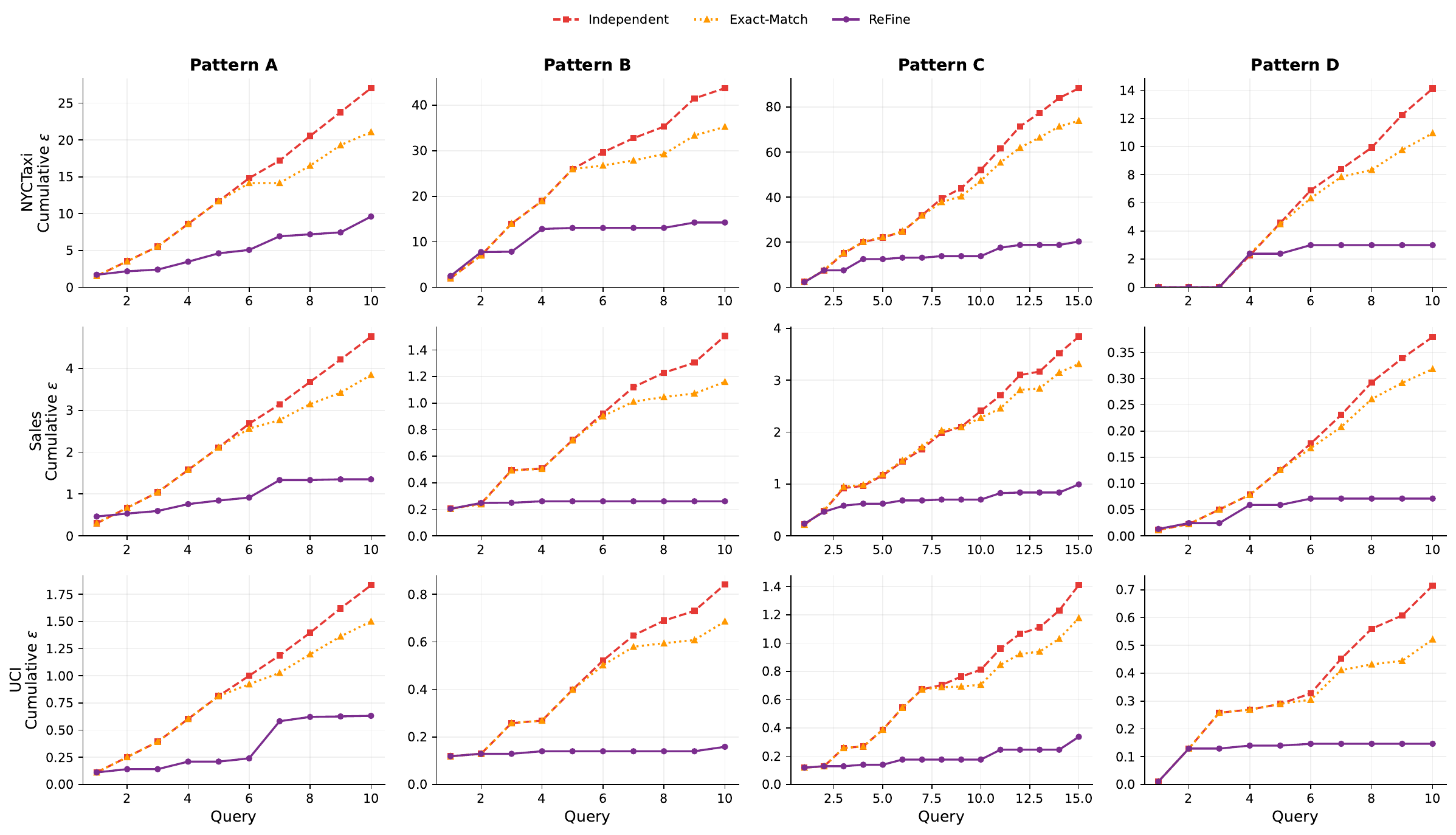}
    \caption{Cumulative privacy cost per query across all 12 dataset/pattern combinations. Exact-Match captures the verbatim repeats present in each session, ending at $\sim 75\%$ to $85\%$ of Independent; \sysname{} grows much more slowly still by also exploiting non-verbatim reuse.}
    \label{fig:exp1-cumulative}
\end{figure*}

Figure~\ref{fig:exp1-cumulative} plots the cumulative privacy cost query by query across all 12 dataset/pattern combinations.

Across these 12 constructed dataset/pattern sessions, \sysname{} reduces cumulative $\epsilon$ by $64\%$ to $83\%$ relative to Independent. Pattern~A averages $68\%$: progressive bound tightening still incurs cost on every query, with savings only diverging sharply at the threshold-change phase (Q8 to Q10). Patterns~B, C, D average $77\%, 76\%, 80\%$ thanks to substructure reuse: conjunctions, disjunctions, and linear combinations of cached scalars compose at $\Delta\epsilon = 0$. Pattern~D peaks at $79\%$ to $81\%$ because its KPI atoms repeat. Across datasets at fixed pattern, NYCTaxi's group-by domain (510 groups) keeps fresh costs high, so Pattern~B savings range $67.5\%$ (NYCTaxi) to $82.7\%$ (Sales). The most extreme: NYCTaxi/C drops from $\epsilon = 88$ (Independent) to $20$ (\sysname{}). Exact-Match captures only verbatim repeats and ends at $75\%$ to $85\%$ of Independent, confirming most refinements are non-verbatim.

On utility evaluation, queries whose $\alpha$ cannot be certified within the per-query cap are denied (rate $\leq 8\%$). On admitted queries ($9{,}000+$), realized FNR is zero and FPR stays within $\alpha$; the largest realized FPR at the tightest setting (Pattern~A) is $0.029$. Results can be found in Table~6 (Appendix~E.1).

\stitle{What drives the benefit.}\label{sec:eval-drivers}
NYCTaxi's $510$-group domain keeps fresh costs high, so Pattern~B saves $67.5\%$ there and $82.7\%$ on Sales. Tighter bounds raise the certification cost and lower the savings from $73\%$ to $49\%$ (Appendix~E.3). Lower verbatim overlap leaves structural reuse available, and \sysname{}'s gains over Exact-Match are largest when overlap is low (Appendix~E.5). The tested workloads use COUNT, AVG, and their linear combinations, and MAX and MIN need separate sensitivity calibration (Appendix~E.6). When no query relates structurally to a cached release, every atom executes fresh and \sysname{} spends the same budget as Independent.

\subsubsection{Session Capacity Under Fixed Budget (RQ2)}
\label{sec:eval-capacity}

\begin{figure*}[t]
    \centering
    \includegraphics[width=0.9\linewidth]{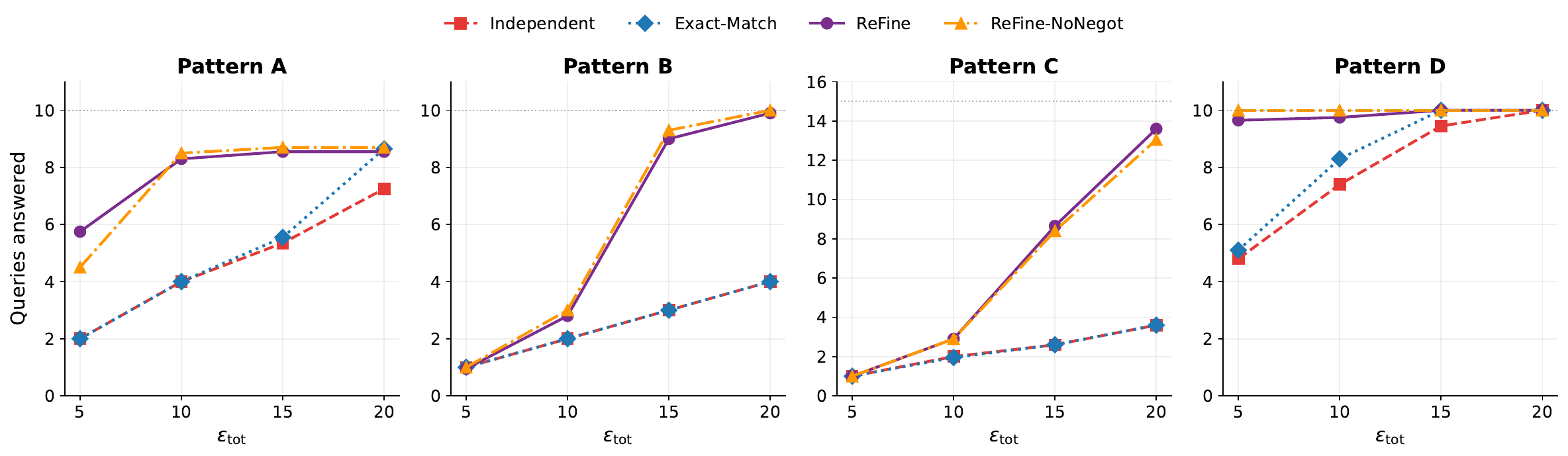}
    \caption{NYCTaxi: queries answered as a function of $\epsilon_{\text{tot}}$ for each session pattern. The dotted horizontal line marks full session completion (10, or 15 for Pattern~C).}
    \label{fig:exp2-capacity}
\end{figure*}

Figure~\ref{fig:exp2-capacity} reports how many of the 10 queries (or 15 for Pattern~C) each algorithm answers on NYCTaxi when the budget for the session $\mathcal{S}$, $\epsilon_{\text{tot}}$, is fixed at $\{5, 10, 15, 20\}$. We omit Sales and UCI: their per-query $\epsilon$ is small enough that every baseline completes the full session at every budget tested (their savings are visible in Figure~\ref{fig:exp1-cumulative}).

On the same sessions, \sysname{} answers up to $3.6\times$ more queries than Independent. NYCTaxi is the discriminating dataset (large group-by domain). At $\epsilon_{\text{tot}} = 10$, Pattern~A: Independent answers $4.0/10$, \sysname{} answers $8.5/10$. At $\epsilon_{\text{tot}} = 20$, Pattern~B: \sysname{} answers all 10 vs.\ Independent's 4; Pattern~C answers $13.8/15$ vs.\ $3.8/15$. Pattern~D saturates at all budgets (cheap KPI atoms, free conjunctions). \sysname{}-NoNegot tracks \sysname{} closely, so negotiation contributes capacity only on individually over-budget queries (examined in RQ4).

\subsubsection{Reuse Strategy Breakdown (RQ3)}
\label{sec:eval-reuse}

To isolate the contribution of each reuse mechanism, we run an ablation on NYCTaxi where we disable individual categories one at a time: bound tightening (C1), threshold reuse (C2), linear combination (C3), predicate decomposition (C4), and substructure reuse (C5). Figure~6 (Appendix~E.2) reports the resulting total $\epsilon$ alongside the full \sysname{} configuration and the Independent baseline. Predicate decomposition is exercised by Pattern~C's sub-population queries and by Pattern~B's Q8 (\texttt{CNT(fare>10 OR fare<5)} $\wedge$ \texttt{AVG(tip)}, whose count atom reuses cached \texttt{CNT(fare>10)} and \texttt{CNT(fare<5)}); Patterns~A and D do not exercise it, so its ablation line tracks Full \sysname{} on those patterns.

No single mechanism dominates across patterns. Pattern~A: disabling bound tightening alone raises cost from $7.6$ to $22.0$ ($+189\%$). Patterns~B/C: most sensitive to lincomb and substructure reuse; disabling predicate decomposition raises Pattern~C from $17.1$ to $20.5$ ($+20\%$) and B from $14.2$ to $16.8$ ($+18\%$). Pattern~D: disabling substructure reuse raises cost from $2.8$ to $9.2$ ($+229\%$). In every pattern, Independent lies far above any single-ablation variant.

\subsubsection{Negotiation Effectiveness (RQ4)}
\label{sec:eval-negotiation}
Pattern~A's Q7 sits at $(\beta, \alpha) = (0.005, 0.05)$, the tightest parameters in the session, and frequently cannot certify $\alpha$ within the per-query cap $\epsilon_{\max}$. Table~\ref{tab:negotiation} reports denial counts on NYCTaxi/A: without negotiation, 27 of the Q7 to Q10 query instances are denied; with negotiation, every query is admitted at $\beta = 0.005$ and average $\alpha' = 0.074$ ($1.48\times$ relaxation), the largest being Q10 ($\alpha' = 0.097$). Sales/A and UCI/A show the same behavior at lower frequency (Sales: 9/100 at Q7; UCI: 1 to 2).

\begin{table}[t]
\caption{Negotiation effectiveness on NYCTaxi / Pattern~A ($\epsilon_{\max}{=}9$, 100 runs).}
\label{tab:negotiation}
\centering\footnotesize
\setlength{\tabcolsep}{4pt}
\begin{tabular}{@{}lrrcc@{}}
\toprule
\textbf{Query} & \textbf{Denials w/o} & \textbf{Denials w/} & $\boldsymbol{\alpha'}$ & $\boldsymbol{\beta'}$ \\
\midrule
Q7 ($\alpha{=}0.05$)         & 19 & 0 & 0.063 & 0.005 \\
Q8 (thr.\ $\times$1.10)      & 1  & 0 & 0.064 & 0.005 \\
Q9 (thr.\ $\times$1.15)      & 4  & 0 & 0.071 & 0.005 \\
Q10 (thr.\ $\times$1.20)     & 3  & 0 & 0.097 & 0.005 \\
\bottomrule
\end{tabular}
\end{table}

\subsubsection{System Overhead (RQ5)}
\label{sec:eval-overhead}

\begin{figure}[h]
    \centering
    \includegraphics[width=\linewidth]{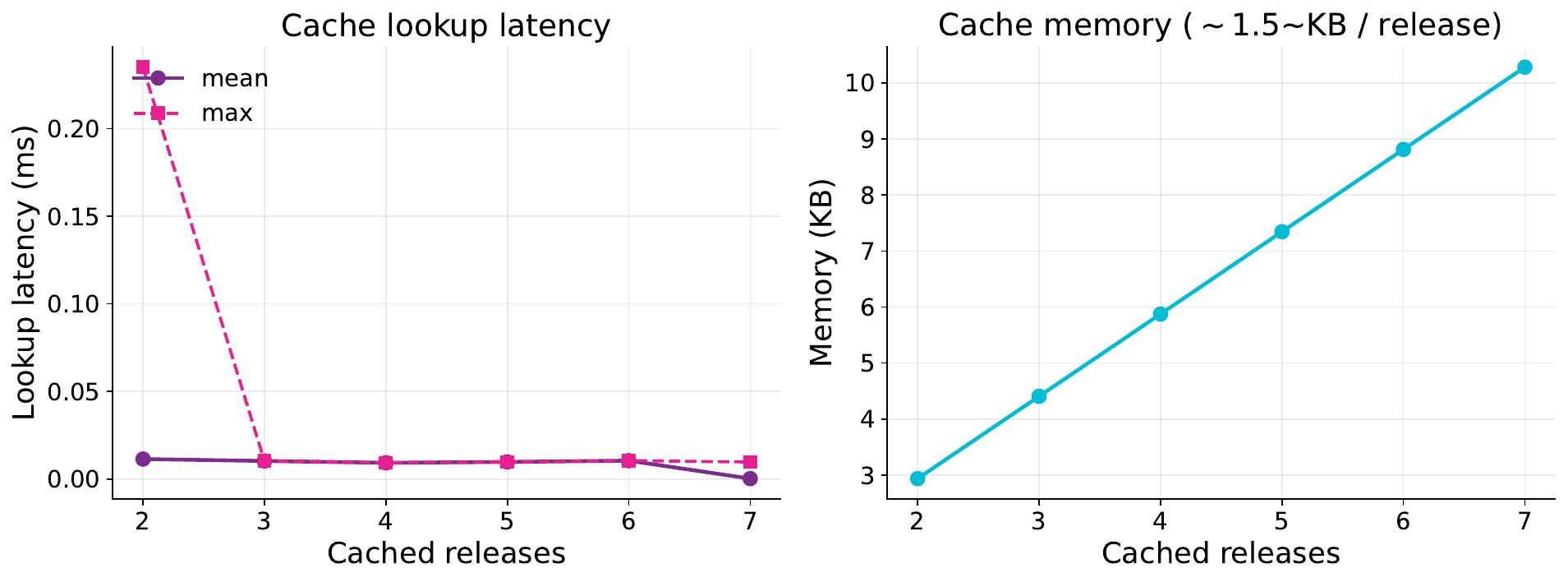}
    \caption{System overhead as the cache fills.}
    \label{fig:exp11-overhead}
\end{figure}

Figure~\ref{fig:exp11-overhead} measures the runtime cost of cache operations as the cache fills. Cache lookup is sub-millisecond throughout: mean $0.008$~ms, with the $0.24$~ms maximum being the cold first lookup (the DP mechanism itself takes ${\sim}0.02$~ms). Latency stays flat as the cache grows, since lookup cost is independent of cache size (as per the complexity analysis in Appendix~B); inserts take microseconds. Memory grows at ${\sim}1.5$~KB per release. Reuse via reclassification is $3.3\times$ faster than executing the underlying mechanism from scratch, so the cache is net-negative overhead.

\stitle{Limitations.}\label{sec:eval-limitations}
There are no public real traces for us to validate the constructed sessions and measure how often each reuse category and unsupported query type occurs in practice. Accuracy-first threshold classification (ProBE, MIDE, TSLM) needs a bounded, computable sensitivity, which COUNT, bounded SUM, and bounded AVG with a minimum group size provide. MEDIAN needs additional sensitivity control~\cite{gillenwater2021quantiles} and has no linear reuse identity, so it is outside our scope.

\section{Related Work}
\label{sec:related}

Differential privacy is a well-studied standard for privacy-preserving data analysis~\cite{kato2022hdpview, tao2022dpxplain, pujol2022multianalyst, zhang2024dpsqlp}. A large body of work answers specific query classes under numerical accuracy targets, including range queries~\cite{li2014dawa, du2021ahead, dharangutte2025range}, linear counting queries~\cite{li2015matrix, mckenna2018hdmm, xiao2023common}, and joins~\cite{kotsogiannis2019privatesql, dong2021residual, dong2022r2t, ghazi2023multitable}, and the sparse vector technique~\cite{dwork2014algorithmic} answers simple threshold queries adaptively; none supports threshold-classification queries with FNR and FPR requirements.

Accuracy-first DP fixes target utility and minimizes privacy. APEx~\cite{ge2019apex} introduced the paradigm for exploration but leaves errors unbounded near thresholds, MIDE~\cite{ghayyur2022mide} bounds only FNs, and ProBE~\cite{lahjouji2024probe} achieves dual $(\beta, \alpha)$ guarantees for complex DS queries; Ligett et al.~\cite{ligett2017accuracy}, DPella~\cite{lobo2020dpella}, and recent accuracy-first mechanisms~\cite{rogers2023adaptive, russo2025quotients, raisa2026accuracyfirst, zhang2026p4t} study the accuracy-constrained setting more broadly; all answer each query independently.

DP caching systems (Turbo~\cite{KostopoulouTCGL23turbo}, CacheDP~\cite{mazmudar2022cache}, DProvDB~\cite{ZhangH23dprovdb}) store noisy answers to reduce cumulative cost, bookkeeping that He and Zhang~\cite{he2024provenance} frame as fine-grained privacy provenance, and LAPRAS~\cite{mundra2026lapras} allocates budget across a predicted query stream; these target numerical error on value-returning workloads, and none caches or reuses set-valued threshold classifications under FNR and FPR guarantees.

A separate line of work re-releases the same statistic at different privacy levels: Koufogiannis et al.~\cite{PrivacyRelax} refine a release to tighter accuracy via correlated noise, Whitehouse et al.~\cite{DBLP:conf/nips/WhitehouseRWR22} via Brownian noise reduction, and Wang et al.~\cite{wang2026multitier} serve one query to multiple trust tiers, bounding cumulative loss by the largest budget. All refine a fixed query; none supports a change to the query's structure, predicates, or thresholds (detailed related work in Appendix~G).

\section{Conclusion}
\label{sec:conclusion}

We proposed \sysname{}, a framework for interactive differentially private decision support that answers new, related queries from cached results at reduced or zero additional privacy cost, with formal FNR and FPR guarantees. \sysname{} combines a reuse taxonomy over five categories of query refinement, a three-layer cache with boundary-indexed lookup, and a negotiation mechanism that turns budget constraints into analyst-facing quality tradeoffs; our evaluation shows large cumulative privacy savings, completing full sessions where independent execution exhausts its budget within a few queries. %
Future work includes non-additive aggregates whose releases do not combine linearly (e.g., MEDIAN), pairing sensitivity-clipping techniques~\cite{wilson2020sql,amin2019bounding} and randomization intervals that report the error of a private median after release~\cite{humphries2026median} with the reuse layer to extend accuracy-first calibration to them, cache validity under data changes, and workload-aware precomputation.
\label{sec:conclusion-end}

\bibliographystyle{ACM-Reference-Format}
\bibliography{references}

\clearpage
\appendix

\section{Additional Algorithm Details}
\subsection{Auxiliary Reuse Algorithms}
\label{sec:appendix-reuse-helpers}

This appendix gives the pseudocode of the optimizer routines invoked by Algorithm~\ref{alg:query-processing}: \textsc{Reuse.Materialize} (Algorithm~\ref{alg:reuse-materialize}), the candidate generators it uses (Algorithm~\ref{alg:reuse-candidate-generators}), and \textsc{Reuse.OptStrategy} (Algorithm~\ref{alg:strategy-select}). \textsc{AtomReuseCandidates} enumerates the reuse plans for one atom $Q_a = (f, g, c)$. \textsc{PredCandidates} yields the ways the cache can supply the predicate $f$ from the lookup result $L[a]$: each candidate is a release set $R_f$ together with a flag $d_f$ recording whether $f$ required decomposition (line~3). For each predicate match, \textsc{AggCandidates} yields the ways to obtain the aggregate $g$ over those releases: a release set $R_g$, a flag $d_g$ recording whether $g$ is derived as a linear combination, and the cached threshold $c_g$ (line~4). Line~5 assembles the plan: \textsc{Plan} stores $R_g$ as the plan's cached releases $p.\mathcal{R}_0$ and sets the flags $p.\text{decomp} = d_f$, $p.\text{lincomb} = d_g$, and $p.\text{shift}$ when the cached threshold differs from the requested one ($c_g \neq c$); line~6 adds the plan to $P$. If no cached candidate exists, the atom's only plan is \textsc{Fresh} (lines~9 to~10). \textsc{SubtreeReuseCandidates} pairs the sub-tree rooted at node $\nu$ with every cached composed release matching it (line~14) and recurses into $\nu$'s children (lines~15 to~16), so every sub-tree of the HAVING tree is checked.
\textsc{Reuse.Materialize} itself is the entry point: it collects the candidate set $P_a$ of every atom (lines~3 to~4) and the substructure plans $S$ over the HAVING tree (line~6), and returns the candidate space $M$ (line~7). \textsc{Reuse.OptStrategy} performs the selection of \S\ref{sec:reuse-pipeline}: starting with no incumbent strategy (line~2), it enumerates the plan partitions of $M$ (line~3) and, for each, the feasible $\beta$-apportionments (line~4); each choice is assembled into a strategy (line~5) and its privacy cost is predicted (line~6); the cheapest strategy found is retained (lines~7 to~8) and returned (line~12).

\begin{algorithm}[ht]
\caption{Reuse.Materialize}
\label{alg:reuse-materialize}
\begin{algorithmic}[1]
\REQUIRE $Q$, $\mathcal{A}$, $B$, $L$, $\mathcal{C}$
\ENSURE $M=(\{P_a\},S)$
\STATE \textbf{function} \textsc{Reuse.Materialize}$(Q,\mathcal{A},B,L,\mathcal{C})$
\STATE $S \leftarrow \emptyset$
\FOR{$Q_a \in \mathcal{A}$}
    \STATE $P_a \leftarrow \textsc{AtomReuseCandidates}(Q_a,L,\mathcal{C})$
\ENDFOR
\STATE $S \leftarrow \textsc{SubtreeReuseCandidates}(\text{root}(B),L)$
\RETURN $(\{P_a\},S)$
\end{algorithmic}
\end{algorithm}

\begin{algorithm}[ht]
\caption{Reuse Candidate Generators}
\label{alg:reuse-candidate-generators}
\begin{algorithmic}[1]
\REQUIRE Atom $Q_a=(f,g,c)$, lookup result $L$, cache $\mathcal{C}$
\ENSURE Atom-level candidate plans $P$
\STATE \textbf{function} \textsc{AtomReuseCandidates}$(Q_a,L,\mathcal{C})$
\STATE $P \leftarrow \emptyset$
\FOR{each $(R_f,d_f) \in \textsc{PredCandidates}(f,L[a])$}
    \FOR{each $(R_g,d_g,c_g) \in \textsc{AggCandidates}(g,R_f,\mathcal{C})$}
        \STATE $p \leftarrow \textsc{Plan}(R_g,d_f,d_g,c_g \neq c)$
        \STATE $P \leftarrow P \cup \{p\}$
    \ENDFOR
\ENDFOR
\IF{$P=\emptyset$}
    \STATE $P \leftarrow \{\textsc{Fresh}(Q_a)\}$
\ENDIF
\RETURN $P$
\Statex
\REQUIRE Boolean-tree node $\nu$, lookup result $L$
\ENSURE Subtree-level candidate plans $S$
\STATE \textbf{function} \textsc{SubtreeReuseCandidates}$(\nu,L)$
\STATE $S \leftarrow \{(\nu,r): r \in L.\textit{subtrees},\ \textsc{Match}(r,\nu)\}$
\FOR{each $\nu' \in \textsc{Children}(\nu)$}
    \STATE $S \leftarrow S \cup \textsc{SubtreeReuseCandidates}(\nu',L)$
\ENDFOR
\RETURN $S$
\end{algorithmic}
\end{algorithm}

\begin{algorithm}[t]
\caption{Reuse.OptStrategy}
\label{alg:strategy-select}
\begin{algorithmic}[1]
\REQUIRE $M=(\{P_a\},S)$, $B$, $(\beta,\alpha)$
\ENSURE $\sigma^*$
\STATE \textbf{function} \textsc{Reuse.OptStrategy}$(M,B,\beta,\alpha)$
\STATE $(\sigma^*, \widehat{\epsilon}^*) \leftarrow (\bot, +\infty)$
\FOR{$\pi \in \textsc{PlanPartitions}(M,B)$}
    \FOR{$\boldsymbol{\beta} \in \textsc{FeasibleBudgets}(\pi,\beta)$}
        \STATE $\sigma \leftarrow \textsc{BuildStrategy}(\pi,\boldsymbol{\beta})$
        \STATE $\widehat{\epsilon} \leftarrow \textsc{PredictCost}(\sigma,\alpha)$
        \IF{$\widehat{\epsilon} < \widehat{\epsilon}^*$}
            \STATE $(\sigma^*, \widehat{\epsilon}^*) \leftarrow (\sigma, \widehat{\epsilon})$
        \ENDIF
    \ENDFOR
\ENDFOR
\RETURN $\sigma^*$
\end{algorithmic}
\end{algorithm}

\subsection{Negotiation Algorithm}
\label{sec:appendix-negotiation}
Algorithm~\ref{alg:negotiate} assembles the counter-offers of \S\ref{sec:negotiation}. The offer set $\mathcal{N}$ starts empty (line~1). When the bound-based branch applies, the offered bounds depend on the trigger: under the pre-execution trigger no answer has been committed, so the best $(\beta', \alpha')$ reachable within $\epsilon_{\text{rem}}$ on the cached release is computed (lines~3 to~4), whereas under the post-execution trigger the bounds certified by the committed answer $\textit{ans}$ are read off by post-processing (lines~5 to~6); the offer over the analyst's own filter $f$ joins $\mathcal{N}$ (line~8). When the coverage-based branch applies, every matching cached release over a related filter $f'$ or aggregate $g'$ contributes an offer: the resolved labels that transfer are collected in $\Lambda_{\text{res}}$ (line~12), the bounds achievable for the unresolved residual within $\epsilon_{\text{rem}}$ are estimated (line~13), and the offer joins $\mathcal{N}$ (line~14). The pooled offers are ranked, preferring offers on the analyst's own atom and breaking ties by proximity $d$ to the request (line~17), and the ranked set is returned (line~18).

\begin{algorithm}[t]
\caption{Negotiation Protocol}
\label{alg:negotiate}
\begin{algorithmic}[1]
\REQUIRE Atom $Q_a$ with filter $f$, aggregate $g$, threshold $c$, and request $(\beta_t, \alpha_t)$; per-query cap $\epsilon_{\max}$; remaining budget $\epsilon_{\text{rem}}$; committed answer $\textit{ans}$ ($\emptyset$ if pre-execution)
\STATE $\mathcal{N} \leftarrow \emptyset$
\IF{bound branch applies}
    \IF{$\textit{ans} = \emptyset$}
        \STATE $(\beta', \alpha') \leftarrow$ best bounds reachable within $\epsilon_{\text{rem}}$ 
    \ELSE
        \STATE $(\beta', \alpha') \leftarrow$ bounds certified by $\textit{ans}$ \hfill $\triangleright$ post-processing
    \ENDIF
    \STATE $\mathcal{N} \leftarrow \mathcal{N} \cup \{(f, \beta', \alpha', \emptyset)\}$
\ENDIF
\IF{coverage branch applies}
    \FOR{each matching cached release over filter $f'$ or aggregate $g'$}
        \STATE $\Lambda_{\text{res}} \leftarrow$ groups whose resolved label transfers
        \STATE $(\beta', \alpha') \leftarrow$ bounds achievable for the unresolved residual within $\epsilon_{\text{rem}}$
        \STATE $\mathcal{N} \leftarrow \mathcal{N} \cup \{(f', \beta', \alpha', \Lambda_{\text{res}})\}$
    \ENDFOR
\ENDIF
\STATE Rank $\mathcal{N}$ by own-atom match first, then by $d(\cdot, (\beta_t, \alpha_t))$
\RETURN $\mathcal{N}$
\end{algorithmic}
\end{algorithm}

\section{Cache Operation Complexity}
\label{sec:app-complexity}

\stitle{Lookup.} Parsing is linear in the query size, and the GROUP BY check (line~3 of Algorithm~\ref{alg:cache-algorithms}) is one hash probe. For each atom, the predicate search traverses the boundary registry of the queried $(g, \mathit{col})$ pair: each step retrieves the candidates at a start boundary in $O(1)$ and advances along end boundaries in sorted order, and the traversal stops after the first $K$ candidates, so the per-atom cost is $O(K)$ registry operations (lines~7 to~8); the aggregate-compatibility check (line~9) is constant per candidate. Sub-tree matching (line~11) visits each node of $B$ once. The total is $O(|\mathcal{A}| \cdot K + |B|)$.

\stitle{Insert.} Each atom adds or updates a constant number of nodes (its predicate, column, and scalar nodes) and performs one ordered insertion into its boundary-registry entry.

\stitle{Eviction.} The four tiers are maintained in LRU order, so selecting a victim takes constant time; evicting an atomic scalar additionally visits its dependent derived scalars and Layer-3 nodes, a cost proportional to the number of dependents.

All costs are independent of the dataset size $|D|$; end-to-end time is dominated by the DP mechanism runs, not the cache (\S\ref{sec:eval-overhead}).

\section{Detailed Proofs}
\label{sec:appendix-proofs}

This appendix gives the proofs of the results stated in \S\ref{sec:algos} and \S\ref{sec:negotiation}. Throughout, we use the ProBE setup: $D$ is the input dataset; $g(\cdot)$ is the true aggregate; $\eta_\lambda$ is the additive noise drawn from a symmetric Laplace distribution with scale $b$; and the noisy release for group $\lambda$ is $\tilde{G}[\lambda] = g(D^f_\lambda) + \eta_\lambda$. The TSLM calibration takes the form
\begin{equation}
\epsilon \;=\; \frac{\Delta g}{u}\,\ln\!\left(\frac{1}{2\beta}\right),
\label{eq:appendix-tslm}
\end{equation}
where $\Delta g$ is the sensitivity of $g$ and $u$ is the half-width of the uncertainty region. Equivalently, given $u$, the Laplace scale is calibrated so that $\Pr[\eta_\lambda \leq -u] \leq \beta$.

\stitle{Preliminaries and assumptions.}
We assume a fixed database, compatible group domains, bounded computable sensitivities, $u>0$, and $0<\beta<1/2$. If $\eta\sim\mathrm{Lap}(b)$, its density is $e^{-|z|/b}/(2b)$, and integrating gives $\Pr[\eta\leq-t]=\Pr[\eta\geq t]=e^{-t/b}/2$ for $t\geq0$. Substituting $b=\Delta g/\epsilon$ yields Eq.~\eqref{eq:appendix-tslm}. For any events $E_i$, the union bound $\Pr[\bigcup_i E_i]\leq\sum_i\Pr[E_i]$ holds without independence, so repeated use of one release and correlated refinement keep the sum bound valid. For negative linear coefficients, the symmetry of the Laplace distribution gives the required upper-tail bound. C3 and C4 apply only when an exact aggregate identity exists, including any intersections or excess sets that the identity needs.

Post-processing of a DP release with public parameters and database-independent randomness spends no additional privacy~\cite{dwork2014algorithmic}. Independent accesses compose sequentially, and correlated refinements follow the joint law in Appendix~C.2. We assume ProBE's certification guarantee for admitted outputs, including composed releases, since the Laplace tail alone yields only the FNR bound. Estimating the FPR from committed noisy state is post-processing, and every rerun is a charged access. For the adaptive transcript argument, every externally visible decision uses public or already committed state, and each invoked primitive provides its stated privacy and certification guarantees. Theorem~\ref{thm:reuse-correct} relies on these assumptions.

ProBE's estimator~\cite{lahjouji2024probe} uses the noisy sets $O_{pp}=\{\lambda:\tilde{G}_i[\lambda]>c_i\}$, $O_p=\{\lambda:\tilde{G}_i[\lambda]>c_i-u_i\}$, and $O_n=\Lambda\setminus O_p$. For a composed answer $O$, it intersects $O_{pp}$ and $O_p$ with $O$ and removes $O$ from $O_n$. It estimates the false-positive and negative counts as $f_{est}=|O_p\setminus O_{pp}|+\beta_i|O_{pp}|$ and $r_{est}=(|O_n|-\beta_i|\Lambda|)/(1-\beta_i)$. When $r_{est}>0$, certification tests $f_{est}/r_{est}\leq\alpha_i$ at the apportioned bound $\alpha_i$, and only a conclusive test certifies. When the test fails, ProBE searches for the largest smaller $u_i$ that passes, reruns TSLM on the affected groups, and checks again. Estimation is post-processing. Independent reruns incur their full calibrated cost, summed as $\Delta\epsilon_\alpha$ even when the query is finally denied, and a RelaxPrivacy refinement costs the difference in cumulative cost. Planning can therefore estimate the certification cost from cached state, and execution determines the actual cost after fresh noise is drawn.

\subsection{Proof of Lemma~\ref{lem:beta-threshold} ($\beta$ is Threshold-Agnostic)}
\label{sec:appendix-proof-beta}

\begin{proof}
Let $r = (\tilde{G}, c, u, \beta, \alpha, \epsilon, \Delta g)$ be a cached release satisfying the $\beta$-FNR guarantee at its original threshold $c$. Fix an arbitrary new threshold $c'$ and a group $\lambda$ in the new true answer set $Q(D)$, i.e.,
\begin{equation}
\lambda \in Q(D) \iff g(D^f_\lambda) > c'. \label{eq:appendix-beta-1}
\end{equation}
Under the decision rule applied with the shifted threshold, the mechanism omits $\lambda$ (a false negative) precisely when $\tilde{G}[\lambda] \leq c' - u$. Substituting $\tilde{G}[\lambda] = g(D^f_\lambda) + \eta_\lambda$,
\begin{align}
\lambda \notin \mathcal{M}_{c'}(D)
& \iff g(D^f_\lambda) + \eta_\lambda \leq c' - u \nonumber\\
& \iff \eta_\lambda \leq (c' - u) - g(D^f_\lambda).
\label{eq:appendix-beta-fn-event}
\end{align}
Conditioned on \eqref{eq:appendix-beta-1}, $g(D^f_\lambda) > c'$ implies
\begin{equation}
(c' - u) - g(D^f_\lambda) \;<\; -u, \label{eq:appendix-beta-2}
\end{equation}
so the event in \eqref{eq:appendix-beta-fn-event} is contained in the larger event $\{\eta_\lambda \leq -u\}$:
\[
\bigl\{\eta_\lambda \leq (c' - u) - g(D^f_\lambda)\bigr\} \;\subseteq\; \{\eta_\lambda \leq -u\}.
\]
Monotonicity of probability gives
\begin{align}
\Pr\bigl[\lambda \notin \mathcal{M}_{c'}(D) \mid \lambda \in Q(D)\bigr]
& \leq \Pr[\eta_\lambda \leq -u]. \label{eq:appendix-beta-3}
\end{align}
By the TSLM calibration~\eqref{eq:appendix-tslm}, $u$ was chosen so that $\Pr[\eta_\lambda \leq -u] \leq \beta$. Substituting into \eqref{eq:appendix-beta-3},
\[
\Pr\bigl[\lambda \notin \mathcal{M}_{c'}(D) \mid \lambda \in Q(D)\bigr] \;\leq\; \beta.
\]
The bound depends only on $u$ and $\beta$, not on $c'$, so the $\beta$-FNR guarantee transfers under any threshold change. \qedhere
\end{proof}

The result is one-sided: the same argument does \emph{not} extend to the FPR bound $\alpha$, because the false-positive event $\{\tilde{G}[\lambda] > c' - u, g(D^f_\lambda) \leq c'\}$ does not collapse to a $c'$-free containment. Phase~2 of ProBE must therefore be re-run with the new threshold to re-enforce $\alpha$, as discussed in \S\ref{sec:reuse-threshold}.

\subsection{Proof of Lemma~\ref{thm:bound-tighten} (Cached Bound Tightening)}
\label{sec:appendix-proof-bound-tighten}

\begin{theorem}[Correlated Noise Property~\cite{PrivacyRelax}]
\label{thm:relax}
Given an initial release $\tilde{G}_1$ at privacy $\epsilon_1$ and a target $\epsilon_2 > \epsilon_1$, RelaxPrivacy produces $\tilde{G}_2$ at privacy $\epsilon_2$ with total cost $\epsilon_{\text{total}} = \epsilon_2$.
\end{theorem}

\begin{proof}
Fix a cached release $\tilde{G}_1$ produced under noise scale $b_1 = \Delta g / \epsilon_1$ with FNR bound $\beta_1$ and uncertainty region $u$. Suppose the analyst requests $\beta_2 < \beta_1$ on the same $Q_a$ (same predicate, aggregate, and threshold).

\emph{Step 1: monotone calibration.} The TSLM relation \eqref{eq:appendix-tslm} implies that, for fixed $\Delta g$ and $u$, $\epsilon$ is strictly decreasing in $\beta$. Hence
\[
\beta_2 \;<\; \beta_1
\;\implies\; \epsilon_2 \;=\; \frac{\Delta g}{u}\,\ln\!\left(\frac{1}{2\beta_2}\right) \;>\; \epsilon_1,
\]
which corresponds to a smaller noise scale $b_2 = \Delta g / \epsilon_2 < b_1$.

\emph{Step 2: correlated-noise release.} \sysname{} invokes RelaxPrivacy~\cite{PrivacyRelax} on the cached release with target privacy loss $\epsilon_2$, obtaining $\tilde{G}_2$ whose marginal is Laplace at scale $b_2$ and whose joint distribution with $\tilde{G}_1$ uses correlated noise. By Theorem~\ref{thm:relax}, the joint output $(\tilde{G}_1, \tilde{G}_2)$ satisfies $\max(\epsilon_1, \epsilon_2)$-differential privacy rather than the sequential $\epsilon_1 + \epsilon_2$. Since $\epsilon_2 > \epsilon_1$, the cumulative cost is exactly
\begin{equation}
\epsilon_{\text{cum}} \;=\; \max(\epsilon_1, \epsilon_2) \;=\; \epsilon_2. \label{eq:appendix-bt-cum}
\end{equation}

\emph{Step 3: incremental cost.} The cost charged at the second release is the difference between the new and prior cumulative costs:
\[
\Delta\epsilon \;=\; \epsilon_{\text{cum}} - \epsilon_1 \;=\; \epsilon_2 - \epsilon_1.
\]
Independently re-executing ProBE at $\beta_2$ would have charged $\epsilon_2$, so reuse via correlated noise saves exactly $\epsilon_1$.

\emph{Step 4: FNR guarantee.} Since $\tilde{G}_2$ has marginal noise scale $b_2 = \Delta g / \epsilon_2$ calibrated to $\Pr[\eta_{b_2} \leq -u] \leq \beta_2$, the threshold-agnostic argument of Lemma~\ref{lem:beta-threshold} (specialized to $c' = c$) gives
\[
\Pr\bigl[\lambda \notin \mathcal{M}_c(D) \mid \lambda \in Q(D)\bigr] \;\leq\; \beta_2,
\]
as required.

\emph{Step 5: the $\min(\alpha_{t+1}, \beta_{t+1})$ clamp.} When the request also carries an FPR target $\alpha_{t+1} < \beta_{t+1}$, Phase~2's lower-tail acceptance region caps the effective FNR target at $\alpha_{t+1}$ (\S\ref{sec:reuse-bounds}), so the release must be calibrated to $\min(\alpha_{t+1}, \beta_{t+1})$. The argument above applies verbatim with $\beta_2$ set to this target, giving the cumulative cost stated in the lemma. Throughout, $(\beta_1, \epsilon_1)$ and $(\beta_2, \epsilon_2)$ correspond to the lemma's $(\beta_t, \epsilon_t)$ and $(\beta_{t+1}, \epsilon_{t+1})$. \qedhere
\end{proof}

\stitle{The refinement joint law.}
For a scalar with $b_j=\Delta g/\epsilon_j$ and $b_2<b_1$, an equivalent construction of RelaxPrivacy's joint distribution~\cite{PrivacyRelax} draws $Z_2\sim\mathrm{Lap}(b_2)$ and independently draws $W=0$ with probability $(b_2/b_1)^2$, otherwise $W\sim\mathrm{Lap}(b_1)$, then sets $Z_1=Z_2+W$. The characteristic function of $Z_1$ is
\[
\frac{1}{1+b_2^2t^2}\left(\frac{b_2^2}{b_1^2}+\frac{1-b_2^2/b_1^2}{1+b_1^2t^2}\right)
=\frac{1}{1+b_1^2t^2},
\]
so both marginals have the required Laplace scales. The pair of releases can be generated from the $\epsilon_2$-DP finer release by adding independent $W$ to obtain the coarser one, proving joint $\epsilon_2$-DP by post-processing. Operationally, refinement samples $Z_2$ conditional on the fixed earlier draw $Z_1$ using this joint law. The vector construction applies this coupling coordinate-wise with the vector's $\ell_1$ sensitivity. Repeated refinements must follow the same coupled process for the joint guarantee to apply to their history.

\subsection{Proof of Theorem~\ref{thm:lincomb-fnr} (FNR Bound for Linear Combinations)}
\label{sec:appendix-proof-lincomb}

The main paper proves the base case $k = 2$. We give the proof for arbitrary $k \geq 1$, which avoids induction by treating signs of the coefficients $a_i$ uniformly through absolute values.

\begin{proof}
Let $\tilde{G}_i = g_i(D^f_\lambda) + \eta_i$ for $i = 1, \ldots, k$, where each $\eta_i$ is drawn from a symmetric Laplace distribution and each pair $(\beta_i, u_i)$ satisfies the TSLM calibration $\Pr[\eta_i \leq -u_i] \leq \beta_i$ on the cached release. Define
\[
\tilde{G}_{\text{new}} \;=\; \sum_{i=1}^{k} a_i \tilde{G}_i \;=\; \underbrace{\sum_{i=1}^{k} a_i\, g_i(D^f_\lambda)}_{f(D^f_\lambda)} \;+\; \sum_{i=1}^{k} a_i \eta_i,
\]
and set the combined uncertainty region
\[
u \;=\; \sum_{i=1}^{k} |a_i|\, u_i.
\]
Fix an arbitrary $\lambda \in Q(D)$, so by definition of the new aggregate $f(D^f_\lambda) > c$.

\emph{Step 1: characterize the false-negative event.} A false negative under the threshold rule $\tilde{G}_{\text{new}} > c - u$ occurs precisely when
\begin{equation}
\sum_{i=1}^{k} a_i\, g_i(D^f_\lambda) \;+\; \sum_{i=1}^{k} a_i \eta_i \;<\; c - u. \label{eq:appendix-lc-fn}
\end{equation}
Combining \eqref{eq:appendix-lc-fn} with $\sum_i a_i g_i(D^f_\lambda) > c$ yields
\begin{equation}
\sum_{i=1}^{k} a_i \eta_i \;<\; -u \;=\; -\sum_{i=1}^{k} |a_i|\, u_i. \label{eq:appendix-lc-noisesum}
\end{equation}

\emph{Step 2: per-coordinate event by contradiction.} Suppose $a_i \eta_i \geq -|a_i|\, u_i$ for every $i \in [k]$. Summing,
\[
\sum_{i=1}^{k} a_i \eta_i \;\geq\; -\sum_{i=1}^{k} |a_i|\, u_i \;=\; -u,
\]
which contradicts \eqref{eq:appendix-lc-noisesum}. Hence, whenever \eqref{eq:appendix-lc-noisesum} holds, there exists at least one index $j \in [k]$ such that
\begin{equation}
a_j \eta_j \;<\; -|a_j|\, u_j. \label{eq:appendix-lc-coord}
\end{equation}
Therefore, as events in the underlying probability space,
\[
\Bigl\{\sum_{i=1}^{k} a_i \eta_i \;<\; -u\Bigr\} \;\subseteq\; \bigcup_{j=1}^{k} \bigl\{a_j \eta_j \;<\; -|a_j|\, u_j\bigr\}.
\]

\emph{Step 3: union bound.}
\begin{equation}
\Pr\!\Bigl[\sum_i a_i \eta_i < -u\Bigr]
\;\leq\; \sum_{j=1}^{k} \Pr\!\bigl[a_j \eta_j < -|a_j|\, u_j\bigr]. \label{eq:appendix-lc-union}
\end{equation}

\emph{Step 4: sign-agnostic per-term bound.} For each $j$, we bound the right-hand term by $\beta_j$ regardless of the sign of $a_j$.
\begin{itemize}
    \item If $a_j > 0$, then $|a_j| = a_j$ and dividing by $a_j > 0$ preserves the inequality:
    $\{a_j \eta_j < -a_j u_j\} = \{\eta_j < -u_j\}$. The TSLM calibration gives $\Pr[\eta_j < -u_j] \leq \beta_j$.
    \item If $a_j < 0$, then $|a_j| = -a_j$, so $-|a_j| u_j = a_j u_j$ and dividing by $a_j < 0$ flips the inequality: $\{a_j \eta_j < a_j u_j\} = \{\eta_j > u_j\}$. By symmetry of the Laplace distribution about zero, $\Pr[\eta_j > u_j] = \Pr[\eta_j < -u_j] \leq \beta_j$.
    \item If $a_j = 0$, both sides of \eqref{eq:appendix-lc-coord} are zero and the event is empty; the term contributes $0 \leq \beta_j$ trivially.
\end{itemize}
In every case, $\Pr[a_j \eta_j < -|a_j| u_j] \leq \beta_j$.

\emph{Step 5: combine.} Substituting the per-term bounds into \eqref{eq:appendix-lc-union},
\[
\Pr\!\Bigl[\sum_i a_i \eta_i < -u\Bigr] \;\leq\; \sum_{j=1}^{k} \beta_j.
\]
Since the false-negative event for $\lambda$ is contained in the event $\{\sum_i a_i \eta_i < -u\}$ (by \eqref{eq:appendix-lc-noisesum}), we obtain
\[
\Pr\bigl[\lambda \notin \mathcal{M}(D) \mid \lambda \in Q(D)\bigr] \;\leq\; \sum_{j=1}^{k} \beta_j.
\]
The bound holds uniformly over $\lambda$ and is independent of the data, so $\text{FNR} \leq \sum_j \beta_j$. \qedhere
\end{proof}

\subsection{Proof of Theorem~\ref{thm:pred-decomp} (Predicate Decomposition)}
\label{sec:appendix-proof-pred-decomp}

The main paper lists the four supported predicate-set operations in \S\ref{sec:reuse-predicate}. We prove each case by deriving an exact identity over true aggregates from additivity of $g$, composing the corresponding cached releases, and reducing to Theorem~\ref{thm:lincomb-fnr}.

\begin{proof}
Throughout, fix an arbitrary group $\lambda \in \Lambda$; all identities below hold for every such $\lambda$, as the FNR bound of Definition~\ref{def:fnr-fpr} requires. All releases involved share the group set $\Lambda$ and the aggregate function $g$; only the filter varies (\S\ref{sec:reuse-predicate}). As in Definition~\ref{def:atomic}, $D^f_\lambda$ denotes the set of tuples of $D$ satisfying both $\lambda$ and the filter $f$. Set operations on filters denote the corresponding Boolean combinations ($\cup$ is disjunction, $\cap$ is conjunction, $\setminus$ is conjunction with the negation), evaluated tuple-wise, so
\begin{equation}
D^{f_1 \circ f_2}_\lambda \;=\; D^{f_1}_\lambda \circ D^{f_2}_\lambda
\qquad \text{for } \circ \in \{\cup, \cap, \setminus\}.
\label{eq:appendix-pd-rowsets}
\end{equation}
Each cached release has the form $\tilde{G}_i = g(D^{f_i}_\lambda) + \eta_i$, where $\eta_i$ is symmetric Laplace noise whose TSLM calibration~\eqref{eq:appendix-tslm} guarantees $\Pr[\eta_i \leq -u_i] \leq \beta_i$.

\emph{Step 1: additivity of $g$.} The theorem restricts $g$ to \emph{additive} aggregates: for any disjoint tuple sets $S$ and $T$,
\begin{equation}
g(S \uplus T) \;=\; g(S) + g(T).
\label{eq:appendix-pd-additive}
\end{equation}
COUNT and SUM satisfy \eqref{eq:appendix-pd-additive}. Two consequences follow. First, for $T \subseteq S$, writing $S = T \uplus (S \setminus T)$ in \eqref{eq:appendix-pd-additive} and rearranging gives the difference rule
\begin{equation}
g(S \setminus T) \;=\; g(S) - g(T) \qquad (T \subseteq S).
\label{eq:appendix-pd-diff}
\end{equation}
Second, for arbitrary $S$ and $T$, writing $S \cup T = S \uplus \bigl(T \setminus (S \cap T)\bigr)$ and applying \eqref{eq:appendix-pd-additive} and then \eqref{eq:appendix-pd-diff} (with $S \cap T \subseteq T$) gives inclusion-exclusion
\begin{equation}
g(S \cup T) \;=\; g(S) + g(T) - g(S \cap T).
\label{eq:appendix-pd-ie}
\end{equation}

\emph{Step 2: exact aggregate identities.} For each of the four cases we exhibit cached filters $f_1, \ldots, f_k$ and coefficients $a_i \in \{-1, +1\}$ such that
\begin{equation}
g(D^{f'}_\lambda) \;=\; \sum_{i=1}^{k} a_i\, g(D^{f_i}_\lambda).
\label{eq:appendix-pd-identity}
\end{equation}

\noindent (1) \emph{Equivalence.} Precondition: $f' \equiv f_{\text{cached}}$, i.e., every tuple satisfies $f'$ iff it satisfies $f_{\text{cached}}$. Then $D^{f'}_\lambda = D^{f_{\text{cached}}}_\lambda$, so $g(D^{f'}_\lambda) = g(D^{f_{\text{cached}}}_\lambda)$; this is \eqref{eq:appendix-pd-identity} with $k = 1$ and $a_1 = +1$ (no additivity is needed).

\noindent (2) \emph{Disjoint union.} Precondition: $f' \equiv f_1 \uplus f_2$ with $f_1$ and $f_2$ cached and disjoint, i.e., $f_1 \cap f_2$ is unsatisfiable, so $D^{f_1}_\lambda \cap D^{f_2}_\lambda = \emptyset$ by \eqref{eq:appendix-pd-rowsets}. Then $D^{f'}_\lambda = D^{f_1}_\lambda \uplus D^{f_2}_\lambda$, and \eqref{eq:appendix-pd-additive} gives
\[
g(D^{f'}_\lambda) \;=\; g(D^{f_1}_\lambda) + g(D^{f_2}_\lambda),
\]
i.e., \eqref{eq:appendix-pd-identity} with $a_1 = a_2 = +1$.

\noindent (3) \emph{Union with overlap.} Precondition: $f' \equiv f_1 \cup f_2$ with $f_1$, $f_2$, and the intersection $f_1 \cap f_2$ all cached. By \eqref{eq:appendix-pd-rowsets} and inclusion-exclusion \eqref{eq:appendix-pd-ie} applied to $S = D^{f_1}_\lambda$ and $T = D^{f_2}_\lambda$,
\[
g(D^{f'}_\lambda) \;=\; g(D^{f_1}_\lambda) + g(D^{f_2}_\lambda) - g(D^{f_1 \cap f_2}_\lambda),
\]
i.e., \eqref{eq:appendix-pd-identity} with $a_1 = a_2 = +1$ and $a_3 = -1$; every term on the right corresponds to a cached release by the precondition.

\noindent (4) \emph{Set difference.} Precondition: $f' \equiv f_1 \setminus f_2$ with $f_1$ and the intersection $f_1 \cap f_2$ cached. By \eqref{eq:appendix-pd-rowsets}, $D^{f'}_\lambda = D^{f_1}_\lambda \setminus D^{f_2}_\lambda = D^{f_1}_\lambda \setminus D^{f_1 \cap f_2}_\lambda$, and $D^{f_1 \cap f_2}_\lambda \subseteq D^{f_1}_\lambda$, so the difference rule \eqref{eq:appendix-pd-diff} gives
\[
g(D^{f'}_\lambda) \;=\; g(D^{f_1}_\lambda) - g(D^{f_1 \cap f_2}_\lambda),
\]
i.e., \eqref{eq:appendix-pd-identity} with $a_1 = +1$ and $a_2 = -1$.

\noindent\emph{The superset instance of (4).} Suppose a cached predicate strictly contains the target, $f_{\text{cached}} \supset f'$, and let $e = f_{\text{cached}} \setminus f'$ denote the excess. Since $f' \subseteq f_{\text{cached}}$, every tuple of $D^{f_{\text{cached}}}_\lambda$ satisfies exactly one of $f'$ and $e$, so $D^{f_{\text{cached}}}_\lambda = D^{f'}_\lambda \uplus D^{e}_\lambda$; additivity \eqref{eq:appendix-pd-additive} and rearranging give
\begin{equation}
g(D^{f'}_\lambda) \;=\; g(D^{f_{\text{cached}}}_\lambda) - g(D^{e}_\lambda).
\label{eq:appendix-pd-superset}
\end{equation}
Unlike cases (2) and (3), the term $g(D^{e}_\lambda)$ need not correspond to any cached release, so \eqref{eq:appendix-pd-superset} alone is not yet a combination of cached aggregates; this is why the theorem requires the excess to be \emph{decomposable} from the cache. Formally, decomposability means that finitely many applications of cases (1) through (4) yield cached filters $f_j$ and coefficients $b_j \in \{-1, +1\}$ with $g(D^{e}_\lambda) = \sum_j b_j\, g(D^{f_j}_\lambda)$; without this precondition no composed release realizing \eqref{eq:appendix-pd-superset} can be formed. Substituting into \eqref{eq:appendix-pd-superset},
\[
g(D^{f'}_\lambda) \;=\; g(D^{f_{\text{cached}}}_\lambda) + \sum_j (-b_j)\, g(D^{f_j}_\lambda),
\]
again an instance of \eqref{eq:appendix-pd-identity} with all coefficients in $\{-1, +1\}$. If the decomposition of $e$ itself invokes the superset instance, the same substitution applies by induction on the number of applications, which is finite by the definition of decomposability. Should a cached release occur more than once across nested substitutions, each occurrence is kept as a separate term $a_i \tilde{G}_i$; Theorem~\ref{thm:lincomb-fnr} does not require the $\tilde{G}_i$ to be distinct (the union bound in \S\ref{sec:appendix-proof-lincomb} is valid for arbitrary, possibly coinciding, events), and the bound $\sum_i \beta_i$ then counts each occurrence.

\emph{Step 3: the composed noisy release.} Let $f_1, \ldots, f_k$ and $a_1, \ldots, a_k$ be as produced by the applicable case, and define $\tilde{G}_{\text{new}} = \sum_{i=1}^{k} a_i \tilde{G}_i$. Substituting $\tilde{G}_i = g(D^{f_i}_\lambda) + \eta_i$ and applying \eqref{eq:appendix-pd-identity},
\begin{align}
\tilde{G}_{\text{new}}
&\;=\; \sum_{i=1}^{k} a_i\, g(D^{f_i}_\lambda) \;+\; \sum_{i=1}^{k} a_i \eta_i \nonumber\\
&\;=\; g(D^{f'}_\lambda) \;+\; \sum_{i=1}^{k} a_i \eta_i.
\label{eq:appendix-pd-release}
\end{align}
The composed release is therefore the true new aggregate plus a signed sum of the cached noise terms. This is exactly the form used in the proof of Theorem~\ref{thm:lincomb-fnr}, with $g_i(D^f_\lambda)$ there read as $g(D^{f_i}_\lambda)$; that proof uses no other property of the cached true values.

\emph{Step 4: FNR bound via Theorem~\ref{thm:lincomb-fnr}.} Suppose $\lambda \in Q(D)$; by Definition~\ref{def:atomic}, $g(D^{f'}_\lambda) > c$, and by \eqref{eq:appendix-pd-identity} equivalently $\sum_{i} a_i\, g(D^{f_i}_\lambda) > c$, which is the hypothesis under which the proof in \S\ref{sec:appendix-proof-lincomb} proceeds. That proof uses only (i)~the form \eqref{eq:appendix-pd-release} of the composed release under the decision rule $\tilde{G}_{\text{new}} > c - u$, (ii)~the marginal TSLM calibration $\Pr[\eta_i \leq -u_i] \leq \beta_i$ of each cached release, and (iii)~symmetry of each Laplace marginal (for the terms with $a_i = -1$); all three hold here. Hence
\[
\Pr\bigl[\lambda \notin \mathcal{M}(D) \mid \lambda \in Q(D)\bigr] \;\leq\; \sum_{i=1}^{k} \beta_i,
\]
with combined uncertainty region $u = \sum_{i=1}^{k} |a_i|\, u_i = \sum_{i=1}^{k} u_i$, since $|a_i| = 1$ for every $i$. No independence assumption on the joint distribution of $(\eta_1, \ldots, \eta_k)$ is required: the argument in \S\ref{sec:appendix-proof-lincomb} proceeds by a union bound over per-release deviation events (Step~3 there) and per-marginal calibration (Step~4 there), both valid for an arbitrary joint distribution of the cached noise draws.

\emph{Step 5: FPR enforcement.} The composition itself makes no FPR claim. As in \S\ref{sec:reuse-cross}, $\tilde{G}_{\text{new}} > c$ is treated as a single atomic query: ProBE's Phase~2 (the FPR-certification step) is run on the composed release $\tilde{G}_{\text{new}}$ at threshold $c$ with uncertainty region $u$, which enforces the $\alpha$ bound of Definition~\ref{def:fnr-fpr}. \qedhere
\end{proof}

\subsection{Proof of Theorem~\ref{thm:reuse-correct} (End-to-End Privacy and Utility)}
\label{sec:appendix-proof-correctness}

\begin{proof}
Let $\mathcal{S}$ be an adaptive session and let $T_{\mathcal{S}}$ be the transcript observed by the analyst, including returned answers, cache-derived labels, denials, negotiation offers, and accepted alternatives. At round $t$, condition on the prior transcript $T_{<t}$ and the cache $\mathcal{C}$ induced by it; the analyst may choose $Q_t$ and any negotiation decision as arbitrary functions of $T_{<t}$. Let $Q_t$ have HAVING clause $B$ over atoms $\mathcal{A} = \{Q_a\}_{a \in \mathcal{A}}$, each $Q_a$ with components $(f_a, g_a, c_a)$, and target bounds $(\beta, \alpha)$ with per-query cap $\epsilon_{\max}$ and remaining budget $\epsilon_{\text{rem}}$. Algorithm~\ref{alg:query-processing} returns either an answer, a denial/counter-offer, or an accepted negotiated alternative, each derived from cached releases plus at most one fresh release per atom. We argue correctness in three parts: (i)~per-atom guarantees, (ii)~compositional guarantees over $B$, and (iii)~transcript-level privacy accounting.

\stitle{(i) Per-atom guarantees.}
Fix an atom $Q_a$ with components $(f_a, g_a, c_a)$ and apportioned sub-bounds $(\beta_a, \alpha_a)$. The plan $p_a \in P_a$ chosen by \textsc{Reuse.OptStrategy} (Algorithm~\ref{alg:strategy-select}) has fields $p_a.\mathcal{R}_0, p_a.\text{decomp},$ $ p_a.\text{lincomb}, p_a.\text{shift}, p_a.\text{tighten}$ (\S\ref{sec:reuse-algorithm}). Each flag triggers a mechanism whose bound guarantee carries through the plan's evaluation:
\begin{enumerate}
    \item \emph{Direct reuse (all flags false).} $p_a.\mathcal{R}_0 = \{r_a\}$ matches $Q_a$ along predicate, aggregate, and threshold, with $r_a.\beta \leq \beta_a$ and $r_a.\alpha \leq \alpha_a$. The output is $r_a$, and both bounds hold by ProBE's original guarantee at the time $r_a$ was produced.
    \item \emph{$p_a.\text{shift}$ set (threshold change).} A cached release for the same predicate and aggregate exists with threshold $c_a^{\text{cached}} \neq c_a$. By Lemma~\ref{lem:beta-threshold}, the $\beta$ guarantee transfers under the new threshold at $\Delta\epsilon = 0$. \sysname{} re-runs Phase~2 of ProBE at threshold $c_a$ (Theorem~4.1 of~\cite{lahjouji2024probe}) to enforce $\alpha_a$.
    \item \emph{$p_a.\text{tighten}$ set (bound tightening).} Lemma~\ref{thm:bound-tighten} produces a release with the new noise scale satisfying the target $\beta_a$ at incremental cost $\epsilon_2 - \epsilon_1$. Phase~2 is re-run at threshold $c_a$ to enforce $\alpha_a$.
    \item \emph{$p_a.\text{lincomb}$ or $p_a.\text{decomp}$ set.} The aggregate or predicate is expressible as a linear combination of cached releases $\tilde{G}_{\text{new}} = \sum_i a_i \tilde{G}_i$. Theorem~\ref{thm:lincomb-fnr} (proved in \S\ref{sec:appendix-proof-lincomb}) gives $\text{FNR} \leq \sum_i \beta_i$, and the apportionment is chosen so $\sum_i \beta_i \leq \beta_a$. For predicate decomposition, Theorem~\ref{thm:pred-decomp} (with $a_i \in \{-1, +1\}$) is the special case. Phase~2 is run on $\tilde{G}_{\text{new}}$ at threshold $c_a$ with combined uncertainty $u = \sum_i |a_i| u_i$ to enforce $\alpha_a$.
    \item \emph{\textsc{Fresh}.} No cached release applies; $Q_a$ is answered by a full ProBE run, which guarantees $(\beta_a, \alpha_a)$ by Theorems~4.1 to~4.5 of~\cite{lahjouji2024probe}.
\end{enumerate}
For \emph{compound} plans (more than one flag set), each mechanism's bound guarantee holds at the step in the chain where it applies, and the final release inherits the bound of the last-applied mechanism (\S\ref{sec:reuse-compound}). In every case, the atomic release satisfies $(\beta_a, \alpha_a)$.

\stitle{(ii) Compositional guarantees.}
The HAVING clause $B$ combines atoms via Boolean operators. By the additive composition property (\S\ref{sec:bg-primitives}), the per-atom bounds compose under both conjunction and disjunction, with $\text{FNR} \leq \sum_a \beta_a$ and $\text{FPR} \leq \sum_a \alpha_a$~\cite{lahjouji2024probe}. The reuse-aware apportionment (Algorithm~\ref{alg:strategy-select}) and the substructure-reuse mechanism (\S\ref{sec:reuse-multi-atom}) jointly select sub-bounds $\{(\beta_a, \alpha_a)\}$ such that the composition over $B$, applied recursively over the minimized tree, yields the requested overall bounds $(\beta, \alpha)$. Combining (i) with the composition rules, the answer to $Q_t$ satisfies $(\beta, \alpha)$.

The same argument covers negotiated outputs. In the post-execution case, the advertised $(\beta',\alpha')$ bounds are certified from the already committed answer $\textit{ans}$ and are therefore a weakening of the original utility claim. In the pre-execution case, bound-based and coverage-based offers are formed from cached releases or from a residual query whose advertised bounds are chosen to fit the remaining budget; if the analyst accepts, the returned alternative is evaluated by the same per-atom mechanisms and Boolean composition above, with $(\beta',\alpha')$ replacing $(\beta,\alpha)$. Thus every accepted alternative satisfies the bounds it advertises.

\stitle{(iii) Privacy accounting.}
We track the cumulative privacy cost contributed by each plan flag (\S\ref{sec:reuse-algorithm}) of every slot in the strategy $\sigma$ returned by Algorithm~\ref{alg:query-processing}:
\begin{itemize}
    \item $p.\text{decomp}$, $p.\text{lincomb}$, $p.\text{shift}$: post-processing of cached releases, so $\Delta\epsilon = 0$ by the post-processing property of differential privacy.
    \item $p.\text{tighten}$ via RelaxPrivacy (tightening $\beta$ from cached cost $\epsilon_t$ to target $\epsilon_{t+1}$): $\Delta\epsilon = \epsilon_{t+1} - \epsilon_t$ by Lemma~\ref{thm:bound-tighten}.
    \item ProBE's Phase~2 re-run on the composed $\tilde{G}$ (at cost $\Delta\epsilon_\alpha$): $\Delta\epsilon = \Delta\epsilon_\alpha$ by ProBE's Theorem~4.1.
    \item \textsc{Reuse.ExecuteBeta} on distinct \textsc{Fresh} atoms: sequential composition (Theorem~\ref{thm:seq-comp}) sums the per-atom $\Delta\epsilon$.
\end{itemize}
\emph{End-to-end.} For each query $q$ reaching the admission test at line~8 of Algorithm~\ref{alg:query-processing}: either the test fails ($\epsilon_{\max} > \epsilon_{\text{rem}}$; no noise added, $\Delta\epsilon_q = 0$), or the query executes: \textsc{Reuse.ExecuteBeta} commits $\Delta\epsilon_\beta \leq \epsilon_{\max}$ (line~13) and \textsc{Reuse.RefineAlpha} commits $\Delta\epsilon_\alpha \leq \epsilon_{\text{rem}}$ (line~15), each deducted unconditionally, so $\Delta\epsilon_q = \Delta\epsilon_\beta + \Delta\epsilon_\alpha$. The admission decision is post-processing of $\textit{ans}$ and adds no cost. Cache hits, cache-derived labels, strategy selection, offer ranking, denials from the pre-execution test, and accept/decline decisions are functions of public query text, public budget state, and previously charged releases, so they are post-processing. Post-execution negotiation is post-processing of the committed $\textit{ans}$; pre-execution negotiation either releases only cache-derived information at $\Delta\epsilon = 0$ or executes an accepted residual alternative with its own committed $\Delta\epsilon$.

Therefore the privacy loss in the full transcript is exactly the sum of committed fresh-execution, Phase~2, and RelaxPrivacy increments. By sequential composition (Theorem~\ref{thm:seq-comp}), the transcript prefix after any round is $\epsilon_{\text{cum}}$-DP for $\epsilon_{\text{cum}} = \sum_q \Delta\epsilon_q$. The pre-execution test and unconditional commitment maintain $\epsilon_{\text{cum}} \leq \epsilon_{\text{tot}}$ inductively. Combining (i)--(iii), every returned answer satisfies its requested or advertised bounds and the full session transcript is $\epsilon_{\text{tot}}$-DP. \qedhere
\end{proof}

\section{Evaluation Setup Details}
\label{sec:appendix-eval-setup}

Table~\ref{tab:datasets} summarizes the datasets, workload attributes, and group spaces used in \S\ref{sec:eval-setup}, and Table~\ref{tab:session-patterns} details the four session patterns.

\begin{table*}[t]
\caption{Datasets, attributes used by query workloads, and group space.}
\label{tab:datasets}
\centering\small
\begin{tabular}{@{}llll@{}}
\toprule
\textbf{Dataset} & \textbf{Records} & \textbf{Attributes used} & \textbf{Groups ($p$)} \\
\midrule
NYCTaxi & 3M   & fareAmt, tipAmt, tollsAmt, congestion, location, date     & 34 loc $\times$ 15 days $=$ 510 \\
Sales   & 1.2M & netTotal, customerId, region, category, city, date         & 43 cit $\times$ 14 days $=$ 602 \\
UCI     & 5M   & age, userType, gender, room, office, date                  & 41 rm  $\times$ 14 days $=$ 574 \\
\bottomrule
\end{tabular}
\end{table*}

\begin{table*}[t]
\caption{Session patterns. Patterns A, B, D contain 10 queries; Pattern C contains 15.}
\label{tab:session-patterns}
\centering\footnotesize
\begin{tabular}{@{}p{3.8cm}p{9.5cm}l@{}}
\toprule
\textbf{Phase} & \textbf{Query Example} & \textbf{Change Type} \\
\midrule
\multicolumn{3}{@{}l}{\textbf{Pattern A: Drill-and-Tighten}} \\
Seed (Q1) & COUNT(*) $\wedge$ AVG(tip), $\beta{=}0.10$, $\alpha{=}0.20$ & (seed) \\
Bound tightening (Q2 to Q7) & Same query, progressively tighten $\beta$ and $\alpha$ & $\beta/\alpha$ \\
Threshold change (Q8 to Q10) & Same query, threshold $\times$1.10, $\times$1.15, $\times$1.20 & Threshold \\
\midrule
\multicolumn{3}{@{}l}{\textbf{Pattern B: Exploratory Branching}} \\
Seed (Q1) & AVG(tip), $\beta{=}0.05$, $\alpha{=}0.15$ & (seed) \\
New atom (Q2, Q4) & AVG(tolls); AVG(congestion) & Atom \\
Linear combination (Q3, Q5, Q9) & AVG(tip) + AVG(tolls); AVG(tip) + AVG(congestion) & Linear combination \\
Conjunction (Q6 to Q8, Q10) & COUNT(fare $>$ 10) $\wedge$ AVG(tip); COUNT(fare $<$ 5) $\wedge$ AVG(tip); COUNT(fare $>$ 10 $\vee$ fare $<$ 5) $\wedge$ AVG(tip) & Aggregate/Predicate \\
\midrule
\multicolumn{3}{@{}l}{\textbf{Pattern C: Unstructured (15 queries)}} \\
Each query & Sample change type from distribution, apply to a randomly selected previous query & Mixed \\
\midrule
\multicolumn{3}{@{}l}{\textbf{Pattern D: KPI Session}} \\
Individual KPIs (Q1 to Q4) & e.g.\ Sales Volume, Regional Sales, User Retention, Conversion Rate & (seed) \\
Combined KPIs (Q5 to Q10) & Conjunctions, disjunctions, bound tightening, threshold changes & Mixed \\
\bottomrule
\end{tabular}
\end{table*}

\section{Additional Experiments}
\label{sec:appendix-extra}

This appendix reports supplementary experiments that probe \sysname{}'s behaviour beyond the main evaluation: realized utility for \sysname{} (\S\ref{sec:app-utility}), a per-category reuse ablation (\S\ref{sec:app-ablation}), sensitivity to the requested utility bounds (\S\ref{sec:app-sensitivity}), behaviour under cache memory pressure (\S\ref{sec:app-eviction}), the effect of query overlap on Exact-Match's value (\S\ref{sec:app-overlap}), and aggregate-function diversity (\S\ref{sec:app-aggregates}). All experiments use the NYCTaxi dataset and Pattern~B as the base workload unless stated otherwise.

\subsection{Realized Utility for \sysname{}}
\label{sec:app-utility}

On utility, Table~\ref{tab:utility} reports realized FNR/FPR. Queries whose $\alpha$ cannot be certified within the per-query cap are denied (rate $\leq 8\%$). On admitted queries ($9{,}000+$), realized FNR is zero and FPR stays within $\alpha$; the largest realized FPR at the tightest setting (Pattern~A) is $0.029$.

\begin{table}[t]
\caption{Realized FNR and FPR for \sysname{} (max over all admitted queries, 100 runs, $\epsilon_{\max}{=}9$). All values satisfy the requested $(\beta, \alpha)$ shown alongside.}
\label{tab:utility}
\centering\small
\setlength{\tabcolsep}{4pt}
\begin{tabular}{@{}lcclcc@{}}
\toprule
\textbf{Pattern} & $\boldsymbol{\beta}$ & $\boldsymbol{\alpha}$ & \textbf{Dataset} & \textbf{max FNR} & \textbf{max FPR} \\
\midrule
\multirow{3}{*}{A} & \multirow{3}{*}{0.005} & \multirow{3}{*}{0.05}
   & NYCTaxi & 0.000 & 0.029 \\
&&& Sales   & 0.000 & 0.022 \\
&&& UCI     & 0.000 & 0.000 \\
\midrule
\multirow{3}{*}{B} & \multirow{3}{*}{0.05} & \multirow{3}{*}{0.15}
   & NYCTaxi & 0.000 & 0.147 \\
&&& Sales   & 0.000 & 0.133 \\
&&& UCI     & 0.000 & 0.096 \\
\midrule
\multirow{3}{*}{C} & \multirow{3}{*}{0.05} & \multirow{3}{*}{0.15}
   & NYCTaxi & 0.000 & 0.147 \\
&&& Sales   & 0.000 & 0.133 \\
&&& UCI     & 0.000 & 0.103 \\
\midrule
\multirow{3}{*}{D} & \multirow{3}{*}{0.05} & \multirow{3}{*}{0.15}
   & NYCTaxi & 0.000 & 0.125 \\
&&& Sales   & 0.000 & 0.133 \\
&&& UCI     & 0.000 & 0.086 \\
\bottomrule
\end{tabular}
\end{table}

\subsection{Reuse Category Ablation}
\label{sec:app-ablation}

\begin{figure*}[t]
    \centering
    \includegraphics[width=\linewidth]{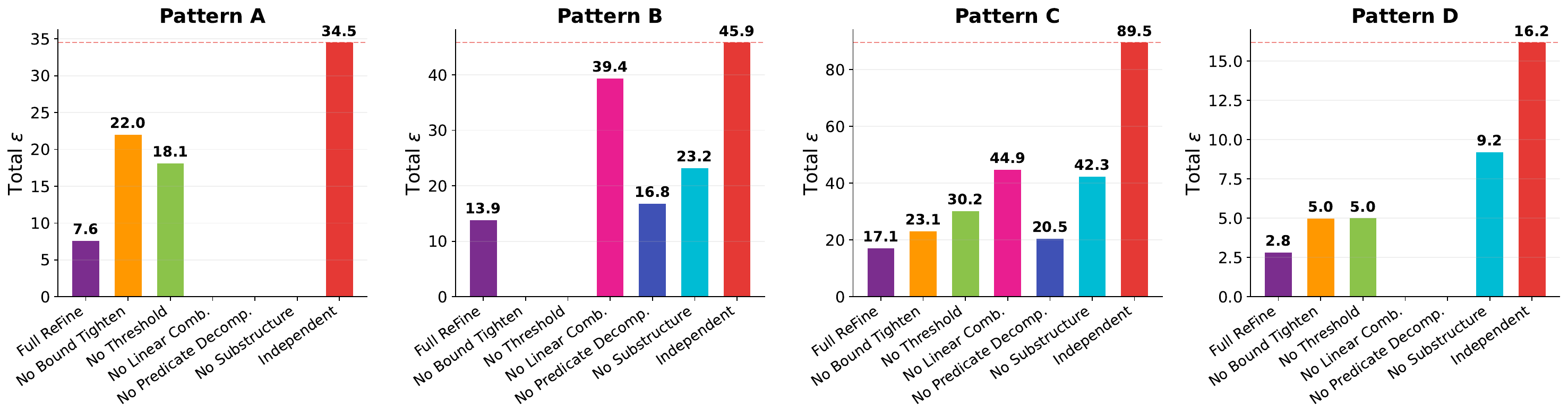}
    \caption{Ablation of \sysname{}'s reuse categories on NYCTaxi (total $\epsilon$, lower is better). The dashed line marks the Independent cost. Each pattern relies on a different subset of mechanisms; disabling the dominant mechanism for a pattern recovers most of the gap to Independent.}
    \label{fig:exp5-ablation}
\end{figure*}

Figure~\ref{fig:exp5-ablation} accompanies the ablation of \S\ref{sec:eval-reuse}: it reports total $\epsilon$ on NYCTaxi when each reuse category is disabled in turn, against full \sysname{} and the Independent baseline.

\subsection{Sensitivity to $(\beta, \alpha)$}
\label{sec:app-sensitivity}

The main evaluation fixes Pattern~B at $(\beta, \alpha) = (0.05, 0.15)$. Here we sweep tightness to confirm that the savings are not an artefact of one parameter choice. We hold the workload fixed and vary $(\beta, \alpha)$ across five levels, from very loose $(0.20, 0.40)$ to very tight $(0.01, 0.05)$.

\begin{figure*}[t]
    \centering
    \includegraphics[width=0.75\linewidth]{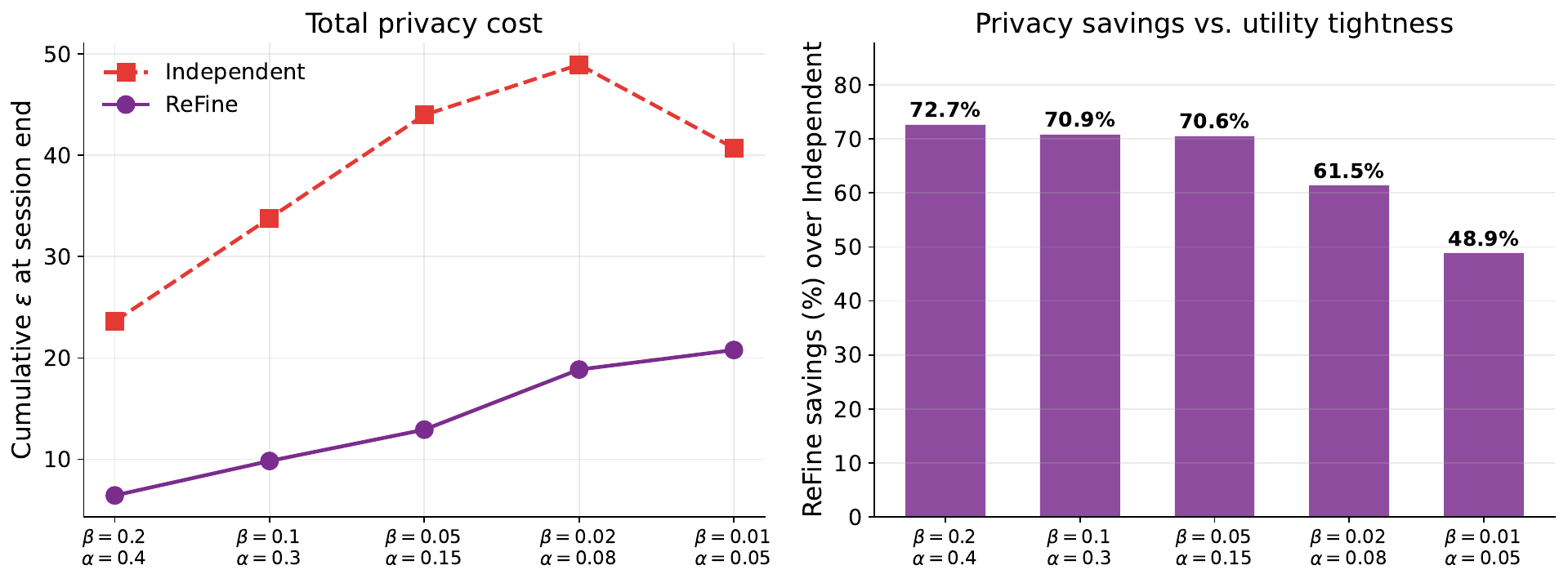}
    \caption{$(\beta, \alpha)$ sensitivity on NYCTaxi / Pattern~B (10 runs per point). Left: cumulative $\epsilon$ at session end for Independent and \sysname{}; the slight non-monotonicity in Independent at the tightest setting is a denial artefact (queries that exceed the budget do not contribute to the sum). Right: \sysname{}'s relative savings.}
    \label{fig:app-sensitivity}
\end{figure*}

Figure~\ref{fig:app-sensitivity} shows that \sysname{} saves $73\%$ at the loosest setting and $49\%$ at the tightest. The savings decrease monotonically in tightness because every query position incurs a non-negligible Phase~2 cost when $\alpha$ is small, narrowing the room for cache reuse. Importantly, savings stay above $48\%$ even at $(\beta, \alpha) = (0.01, 0.05)$, where the analyst is asking for a $1\%$ false-negative bound and a $5\%$ false-positive bound on every query. We conclude that \sysname{}'s advantage is robust across the realistic range of utility requests.

\subsection{Cache Eviction}
\label{sec:app-eviction}

The main evaluation reports zero eviction events because Pattern~B's seven distinct atomic releases fit in any reasonable cache. To stress-test \sysname{}'s eviction policy (Algorithm~\ref{alg:evict}), we extend Pattern~B to a 50-query session by repeating the 10-query block five times, and cap the cache at $\{2, 3, 4, 5, 7, \infty\}$ atomic releases.

The policy evicts in increasing order of recomputation cost across four tiers ($T_1$ derived scalars, $T_2$ superseded releases, $T_3$ atomic scalars, $T_4$ Layer-1/3 metadata), draining the lowest non-empty tier in LRU order; evicting an atomic scalar cascades to its dependents (Algorithm~\ref{alg:evict}).

\begin{algorithm}[t]
\caption{Cache Eviction}
\label{alg:evict}
\begin{algorithmic}[1]
\REQUIRE Cache $\mathcal{C}$ with tiers $(T_1, T_2, T_3, T_4)$, target free bytes $b$
\WHILE{$\textsc{FreeBytes}(\mathcal{C}) < b$}
    \STATE $i \leftarrow \min\{j : T_j \neq \emptyset\}$
    \STATE $e \leftarrow \textsc{LRU}(T_i)$;\quad $\textsc{Evict}(e)$
    \IF{$i = 3$}
        \FORALL{$d \in \textsc{Dependents}(e)$}
            \STATE $\textsc{Evict}(d)$
        \ENDFOR
    \ENDIF
\ENDWHILE
\end{algorithmic}
\end{algorithm}

\begin{figure*}[t]
    \centering
    \includegraphics[width=0.75\linewidth]{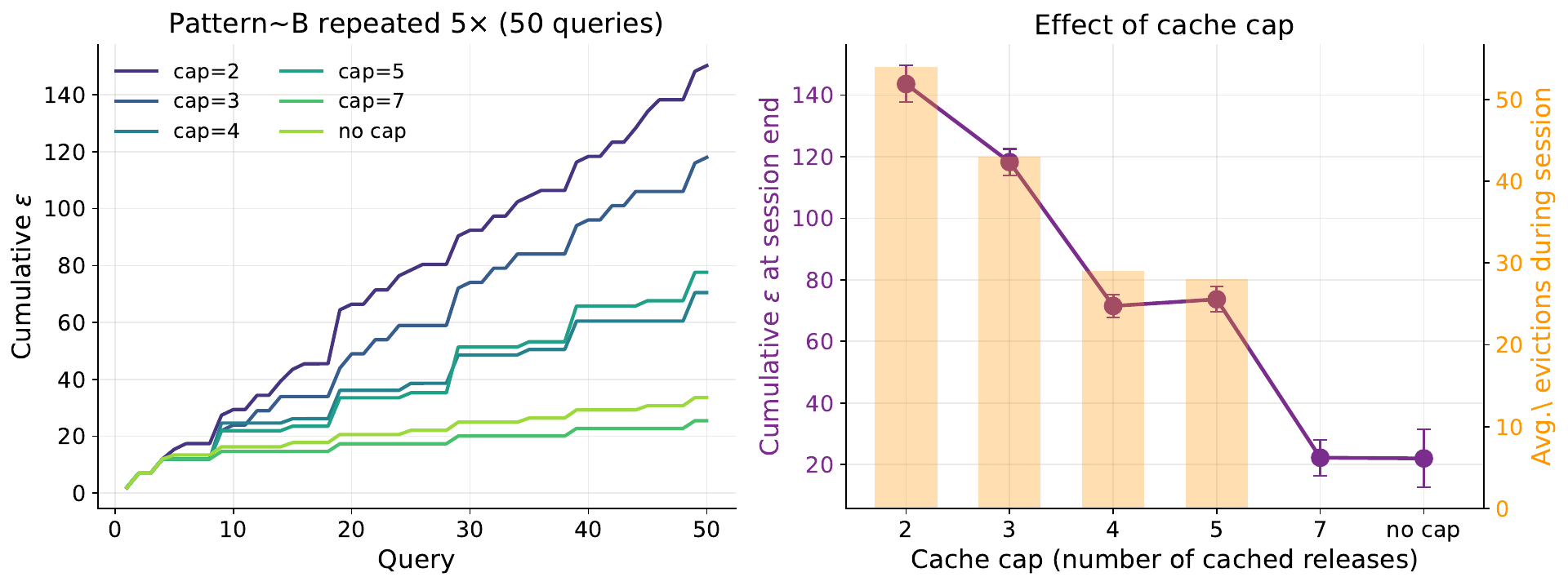}
    \caption{Cache eviction on a 50-query session (Pattern~B repeated $5\times$). Left: cumulative $\epsilon$ over the session for each cache cap. Right: final cumulative $\epsilon$ (purple) and average eviction count (orange) as the cap varies.}
    \label{fig:app-eviction}
\end{figure*}

Figure~\ref{fig:app-eviction} reports cumulative $\epsilon$ over the session and the final-versus-cap relationship. With $\geq 7$ atomic releases of cache, the entire session fits and \sysname{} accumulates $22.0$~$\epsilon$ across the 50 queries, an effective per-query cost of $0.44$. Tightening the cap forces re-fresh on cache misses and cumulative cost grows: at cap $= 4$ it reaches $71.5$ ($3.2\times$ more than the no-cap setting), and at cap $= 2$ it reaches $143.6$ ($6.5\times$ more). The eviction count grows correspondingly from $0$ at cap $\geq 7$ to $54$ at cap $= 2$. The takeaway is that the privacy-cost penalty for eviction is substantial, which validates Algorithm~\ref{alg:evict}'s tier-ordering: derived scalars and tightened releases are evicted first because they are recomputable at zero or low cost, while atomic scalars (whose eviction forces re-fresh at full $\epsilon$) are kept as long as possible.

\subsection{Effect of Query Overlap}
\label{sec:app-overlap}

The main evaluation fixes the verbatim-repeat rate at $\approx 20\%$. Here we vary the rate from $0\%$ to $40\%$ on Pattern~B to see how Exact-Match's value tracks with workload overlap.

\begin{figure*}[t]
    \centering
    \includegraphics[width=0.75\linewidth]{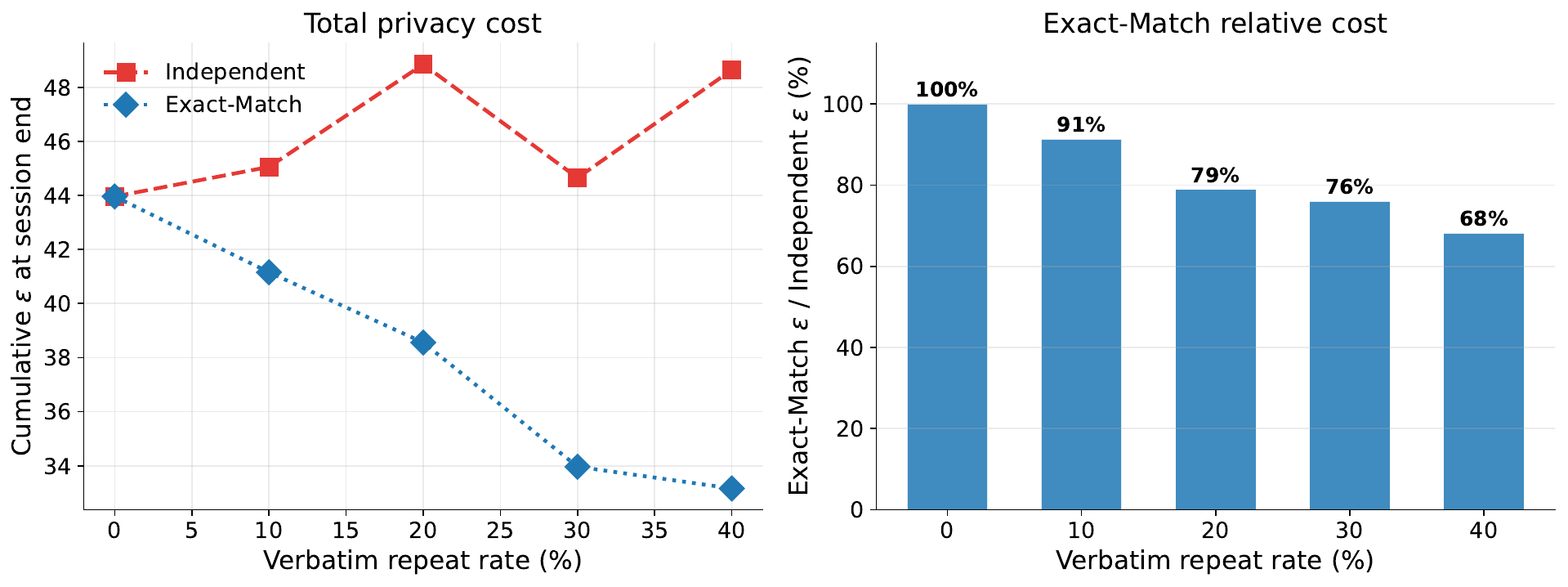}
    \caption{Effect of repeat rate on Pattern~B (10 runs per point). Left: cumulative $\epsilon$ at session end. Right: Exact-Match's cost relative to Independent. As repeats grow more frequent, Exact-Match captures more savings; \sysname{}'s additional gains over Exact-Match are largest when overlap is low.}
    \label{fig:app-overlap}
\end{figure*}

Figure~\ref{fig:app-overlap} shows that Exact-Match's relative cost drops monotonically as the workload becomes more overlapping: from $100\%$ of Independent at $0\%$ repeats (no value) down to $68\%$ at $40\%$ repeats. Independent's absolute total fluctuates with the random choice of which earlier query is repeated (a high-cost query repeating gives a higher Independent total). The qualitative observation is that equality-based caching has value only when sessions actually contain repeats, and that value scales linearly with the repeat rate, while \sysname{}'s reuse pipeline (which subsumes verbatim caching as a special case) captures the same wins plus the structural and parameter variations that dominate the rest of the workload.

\subsection{Aggregate-Function Diversity}
\label{sec:app-aggregates}

The four session patterns evaluated in the main paper already exercise three classes of aggregate function: \texttt{COUNT} (e.g., \texttt{CNT(fare\,>\,10)} in Pattern~B and the volume KPIs in Pattern~D), \texttt{AVG} (\texttt{AVG(tip)}, \texttt{AVG(tolls)}, \texttt{AVG(congestion)} in Pattern~B), and linear combinations of these (e.g., \texttt{AVG(tip)\,+\,AVG(tolls)} in Pattern~B's Q3). The reuse mechanisms in \S\ref{sec:algos} are aggregate-agnostic: both phases of ProBE (TSLM in Phase~1 and the uncertain-region tightening in Phase~2) operate on a noisy aggregate vector $\tilde{G}$ regardless of how it was computed, and the function-transform category (Category~3) explicitly admits any monotone or linear-combination relationship between cached and requested aggregates. The savings reported in \S\ref{sec:eval-privacy} therefore already span more than one aggregate type per pattern. \texttt{SUM} reduces to a special case of linear combination, and \texttt{MAX}/\texttt{MIN} are compatible with the monotone-transform case of \S\ref{sec:reuse-lincomb-detail}, though their sensitivity behavior differs and requires separate calibration; we leave a quantitative evaluation of these aggregates to future work.

\section{Status-Transfer Rules for Coverage-Based Negotiation}
\label{sec:appendix-transfer}

Tables~\ref{tab:monotonicity} and~\ref{tab:bounding} give the complete set of status-transfer rules used by coverage-based negotiation (\S\ref{sec:neg-coverage}) for the $> c$ condition; the $< c$ condition mirrors each entry. We write $\uparrow$ for a resolved-above label and $\downarrow$ for resolved-below.

\begin{table}[H]
\caption{Filter change: monotonicity transfer.}
\label{tab:monotonicity}
\centering\small
\begin{tabular}{@{}lcc@{}}
\toprule
\textbf{Aggregate} & \textbf{Widen ($f' \!\supset\! f$)} & \textbf{Narrow ($f' \!\subset\! f$)} \\
\midrule
COUNT, MAX, SUM$^{\dagger}$ & $\uparrow \to \uparrow$ & $\downarrow \to \downarrow$ \\
MIN & $\downarrow \to \downarrow$ & $\uparrow \to \uparrow$ \\
AVG & --- & --- \\
\bottomrule
\end{tabular}
\par\smallskip
{\footnotesize $^{\dagger}$SUM on non-negative data; with negative values it is non-monotone, like AVG.}
\end{table}

\begin{table}[H]
\caption{Aggregate change: bounding transfer.}
\label{tab:bounding}
\centering\small
\begin{tabular}{@{}llll@{}}
\toprule
\textbf{Relationship} & \textbf{Cached} & \textbf{Requested} & \textbf{Transfer} \\
\midrule
COUNT(*) $\ge$ COUNT(\textsc{dist.}) & COUNT(*) & COUNT(\textsc{dist.}) & $\downarrow \to \downarrow$ \\
MIN $\le$ AVG $\le$ MAX & MAX & AVG & $\downarrow \to \downarrow$ \\
MIN $\le$ AVG $\le$ MAX & MIN & AVG & $\uparrow \to \uparrow$ \\
SUM $\ge$ MAX (non-neg.) & SUM & MAX & $\downarrow \to \downarrow$ \\
\bottomrule
\end{tabular}
\end{table}

\section{Detailed Related Work}
\label{sec:appendix-related}

\stitle{DP query answering.} Differential privacy is a well-studied standard for privacy-preserving data analysis. A large body of work answers specific query classes under numerical accuracy targets: range queries via workload-aware decomposition~\cite{li2014dawa}, hierarchical decomposition under local DP~\cite{du2021ahead, yang2020mdrange}, and correlated input perturbation with externally specified accuracy targets~\cite{dharangutte2025range}; linear counting queries via the matrix mechanism~\cite{li2015matrix} and its high-dimensional and workload-adaptive extensions~\cite{mckenna2018hdmm, mckenna2020workload}, adaptive mechanism selection~\cite{xiao2023common}, and sketch-based histograms~\cite{lebeda2023misragries}; and joins, whose sensitivity is the central difficulty, via private SQL engines~\cite{kotsogiannis2019privatesql}, local-sensitivity computation~\cite{tao2020localsens}, residual sensitivity~\cite{dong2021residual}, instance-optimal truncation~\cite{dong2022r2t}, and multi-table release~\cite{ghazi2023multitable}. System-level platforms include GUPT~\cite{mohan2012gupt}, materialized DP views~\cite{kato2022hdpview}, private explanations for aggregate answers~\cite{tao2022dpxplain}, multi-analyst budget management~\cite{pujol2022multianalyst}, and deployed DP stream processing~\cite{zhang2024dpsqlp}. Approximate query processing~\cite{chaudhuri2017aqp} similarly lets analysts trade accuracy for cost, motivating explicit accuracy contracts. All of this work measures utility as numerical error on value-returning queries; none supports threshold-classification queries with FNR and FPR requirements, and none reuses released state across a session of related queries.

\stitle{Accuracy-first DP.} Classical deployments are privacy-first: a budget is fixed and utility maximized~\cite{erlingsson2014rappor, fanti2016rappor}, at a utility cost that can be substantial in official statistics~\cite{haney2017utility}. Accuracy-first work inverts this contract. Ligett et al.~\cite{ligett2017accuracy} introduce ex-post privacy and noise reduction to meet an accuracy target at minimal budget, and Rogers et al.~\cite{rogers2023adaptive} give privacy filters that let such mechanisms compose adaptively under one overall budget. DPella~\cite{lobo2020dpella} provides a programming framework with static accuracy bounds, extended recently to data-dependent accuracy for quotients~\cite{russo2025quotients}; R{\"a}is{\"a} et al.~\cite{raisa2026accuracyfirst} develop accuracy-first R{\'e}nyi DP with post-processing immunity. For decision support specifically, APEx~\cite{ge2019apex} answers aggregate threshold queries but leaves errors unbounded in an uncertainty region near the threshold, MIDE~\cite{ghayyur2022mide} bounds the FNR of single-condition queries via TSLM, and ProBE~\cite{lahjouji2024probe} attains dual $(\beta, \alpha)$ guarantees for complex queries through Lagrangian budget apportionment; Tran et al.~\cite{tran2021fairness} study the downstream fairness of decisions made on DP data. All of these answer each query independently and pay full cost for every refinement.

\stitle{DP caching and workload reuse.} Turbo~\cite{KostopoulouTCGL23turbo}, CacheDP~\cite{mazmudar2022cache}, and DProvDB~\cite{ZhangH23dprovdb} cache noisy answers so that repeated or overlapping value-returning queries avoid fresh budget, tracking numerical error bounds; LAPRAS~\cite{mundra2026lapras} uses a predicted query set to answer expected queries with an offline-optimal mechanism and paces a residual budget over the unpredicted remainder. The cached state, reuse conditions, and composition rules of these systems are tied to numerical error on value-returning queries. Reusing threshold classifications instead requires caching the full DP release (noisy aggregate, uncertainty margin, achieved bounds), deciding reuse by whether a cached release still supports a threshold decision at the requested $(\beta, \alpha)$, and composing FNR and FPR through Boolean operators, which is the gap \sysname{} fills.

\stitle{Gradual and multi-level release.} Koufogiannis et al.~\cite{PrivacyRelax} release the same statistic at progressively tighter accuracy using correlated noise, so that the cumulative cost collapses to the tightest level; Whitehouse et al.~\cite{DBLP:conf/nips/WhitehouseRWR22} achieve the same via Brownian noise reduction; Wang et al.~\cite{wang2026multitier} serve one query to analysts at different trust tiers while bounding cumulative loss by the largest budget. These mechanisms refine a fixed query and support no change to its structure, predicates, or thresholds; \sysname{} invokes gradual release only as a per-atom primitive inside a framework that handles such changes.

\stitle{Adaptive mechanisms and composition.} The sparse vector technique~\cite{dwork2014algorithmic} answers simple numerical threshold queries adaptively but does not address complex aggregate threshold queries with FNR/FPR requirements. Advanced composition~\cite{dwork2010boosting}, optimal composition~\cite{kairouz2015composition}, privacy odometers~\cite{rogers2016privacy}, and relaxations such as R{\'e}nyi DP~\cite{mironov2017renyi} and Gaussian DP~\cite{dong2022gaussiandp} tighten the accounting of fresh mechanism invocations. They are orthogonal to \sysname{}, which reduces the number and cost of such invocations via reuse; we report sequential composition for clarity, and \sysname{}'s incremental costs compose with these accountants for further savings.

\end{document}